\documentclass{article}
\PassOptionsToPackage{hidelinks}{hyperref}

\usepackage[margin=1.0in,footskip=0.2in]{geometry}
\usepackage{parskip}
\usepackage[switch]{lineno}

\usepackage[english]{babel}
\usepackage{csquotes}
\usepackage{textcomp} 
\usepackage{newunicodechar}
\newunicodechar{₂}{$_2$}
\usepackage{orcidlink}

\usepackage{amsmath}
\usepackage{siunitx}
\usepackage[dvipsnames,table]{xcolor}

\usepackage{graphicx}
\usepackage{float}
\usepackage[section]{placeins}
\usepackage{booktabs}
\usepackage{tabularx}
\usepackage{multirow}
\usepackage{caption}
\usepackage{subcaption}

\usepackage[
  backend=biber,
  style=authoryear,
  sorting=nyt,
  maxcitenames=2,
  maxbibnames=99,
  uniquename=false,
  uniquelist=false,
  natbib=true
]{biblatex}
\newcommand{\COtwo}{CO$_2$}

\title{Supply-side delivery risk changes the value of electric vehicle demand flexibility and vehicle-to-grid technology in Europe}
\date{} 

\author{%
  \normalsize
  \begin{tabular}{c@{\hspace{1.2em}}c@{\hspace{1.2em}}c@{\hspace{1.2em}}c@{\hspace{1.2em}}c}
    Katherine Shaw\,\orcidlink{0009-0007-4619-8760}\thanks{Present address: Eclipse Power Group.} & Andy Hackett\,\orcidlink{0009-0003-0947-9361} & Ian Goddard\,\orcidlink{0000-0002-8444-1449} & Amber Woodward\,\orcidlink{0009-0003-1243-0112} & Gus Chadney\,\orcidlink{0009-0006-0180-2701} \\
    {\footnotesize Centre for Net Zero} & {\footnotesize Centre for Net Zero} & {\footnotesize Centre for Net Zero} & {\footnotesize Centre for Net Zero} & {\footnotesize Centre for Net Zero}
  \end{tabular}%
}

\date{Preprint, not peer reviewed. December 2026}

\hypersetup{pdftitle={Supply-side delivery risk changes the value of electric vehicle demand flexibility and vehicle-to-grid technology in Europe}, pdfauthor={Katherine Shaw, Andy Hackett, Ian Goddard, Amber Woodward, Gus Chadney}}

\begin{document}

\maketitle

\begin{abstract}

Europe’s power system decarbonisation plans depend on supply-side infrastructure and technologies whose delivery may fall short. We use a sector-coupled European model to consider how this affects the role of demand flexibility, assessing smart charging of electric vehicles (EVs) and vehicle-to-grid (V2G) under a central pathway and scenarios constraining transmission expansion, hydrogen-fuelled generation and carbon removal technology. Smart charging reduces system costs by up to 3.7\% by 2050 in the central pathway, with savings rising with participation and shifting from avoided gas-generation operating costs towards avoided investment in storage, network and firm capacity. When all three supply-side constraints apply, savings from smart charging rise to approximately 5.7\%. V2G adds little system value once smart charging is widespread in the central pathway, but when all three constraints apply, the system relies more heavily on storage and V2G’s incremental value rises more than fivefold at full participation. Our results show that EV demand flexibility should be a core component of energy infrastructure planning, and its value to the system depends in part on which supply-side delivery risks occur together.

\end{abstract}

\section{Introduction}

As Europe electrifies and expands variable renewable generation, its power system needs more flexibility to balance supply and demand. Decarbonisation pathways typically assume that, alongside stationary storage, low-carbon flexibility will increasingly come from new transmission, hydrogen-fuelled firm capacity and carbon removal technology to offset emissions \citep{Brown_2018, victoria2019role, Hofmann_2025}. These face material delivery risk. Around 30\% of the European Union’s cross-border projects of common interest are delayed, and transmission investment in both Europe and the United States is falling short of the pace required for cost-effective grid decarbonisation \citep{acer2024cct, Ritter_2019, DavisHausmanRose2023}. Globally, only 0.3 GW of the 4.3 GW of electrolyser capacity for green-hydrogen production announced for 2023 was ultimately installed and operational \citep{Odenweller_Ueckerdt_2025}. Finally, EU plans for carbon management technology require geological storage of at least 50\,Mt\COtwo{} per year by 2030, from a base of almost nothing today \citep{EC_2025_ICM}.

Electricity system flexibility needs are rising sharply. European flexibility needs linked to generation and demand variability are projected to double between 2025 and 2033 \citep{ENTSOE_2024_FlexibilityNeeds}. Fossil-fuelled dispatchable generation still provides much of this flexibility, maintaining emissions and leaving electricity prices exposed to global markets: even where gas supplies less than 8\% of generation, it can set the marginal price around half of the time \citep{Franken_Riepin_Brown_2026}. EU planners are now required to account for flexibility explicitly: under the 2024 electricity market design reform, a Flexibility Needs Assessment will be conducted every two years, with the first of these due in 2027 \citep{acer2025fnaMethodology}. What those assessments assume about demand-side flexibility will shape how much supply-side infrastructure investment is judged necessary.
 
Transport electrification is the largest single source of new electricity demand in European system operator scenarios, which project demand for transport rising 15 to 17-fold by 2050 \citep{ENTSOE_ENTSOG_2025_TYNDP}. It also creates a large, distributed battery fleet. Unidirectional smart charging (V1G) provides demand flexibility by shifting charging between hours \citep{Mangipinto_2022}, while vehicle-to-grid (V2G) additionally allows vehicles to export stored energy \citep{Kempton_Tomic_2005}. National studies consistently find that EV flexibility lowers system costs \citep{Franken_2025, bogdanov2024role, Frank2025,Hvidsten_2025}. At European scale, a recent analysis that co-optimises charging infrastructure with a 2050 energy system finds that V1G captures most of the available savings (2.2--4.5\% of system costs), while V2G adds at most €2.5 billion per year, chiefly in solar-dominated systems with limited grid expansion \citep{Sanvito_2026}. Other work finds diminishing returns to EV fleet participation \citep{owens2022can,Franken_2025} and to vehicle availability \citep{bucksteeg2026plugged}.

Two important questions remain open. First, it is unclear how the incremental system value of bidirectional over unidirectional charging changes as smart charging participation grows through the transition. Second, most continental studies evaluate a single future year in which the supply-side alternatives to flexibility are available whenever they are cost-optimal. The impact of EV flexibility, including the modest effect of V2G found in central scenarios, is therefore measured against a system in which everything else arrives on time. Where delivery risk is studied, it is usually confined to a single technology, most often transmission \citep{Cao_2021, Neumann_Brown_2023}.

To answer these questions, we evaluate EV flexibility against multiple supply-side delivery risks using PyPSA-Eur-Flex, a sector-coupled cost-optimisation model built on PyPSA-Eur \citep{Horsch_2018}, run with myopic foresight from 2025 to 2050 at 39 nodes. We vary smart charging participation from 10\% to 100\% of the EV fleet, with and without V2G, in the central pathway, and evaluate full participation across five supply-side futures in which transmission expansion, carbon removal technology (direct air capture, DAC) and hydrogen-fuelled generation are constrained individually and in combination (Tables 1 and 2).

We find that flexible EV charging tracks local renewable surplus, and that during prolonged scarcity periods the flexible fleet, including V2G-capable vehicles, acts mainly as a controllable load rather than a net source of energy. Smart charging lowers system costs in every future we test, with savings that grow with every participating vehicle and shift from avoided gas generation to avoided storage, network and firm capacity. The increment from V2G shrinks as smart charging spreads. However, because flexibility displaces whichever balancing resource is marginal, its value depends on which supply-side technologies Europe delivers: when hydrogen-fuelled generation, carbon removal and transmission expansion all fall short, V2G recovers more than five times its central value. For planners, this makes smart charging a no-regret option and V2G a hedge against supply-side delivery failure, and suggests flexibility should be assessed against potential delivery delays, not only a central pathway in which everything arrives on time.

\begin{table}[H]
\centering
\footnotesize
\setlength{\tabcolsep}{3pt}
\renewcommand{\arraystretch}{0.88}

\begin{minipage}[t]{0.48\linewidth}
\textbf{Table~1 $|$ Supply-side scenarios.}
\par\smallskip
\begin{tabularx}{\linewidth}{>{\raggedright\arraybackslash}p{2.35cm} X}
\toprule
\textbf{Supply-side pathway} & \textbf{Scenario description} \\
\midrule
Central Pathway & Unconstrained transmission, hydrogen-for-power and DAC. \\
\addlinespace
Transmission Restriction & Cross-border expansion capped at $1.5\times$ present volume. \\
\addlinespace
Carbon Removal (DAC) Restriction & DAC disabled; no atmospheric $\text{CO}_2$ removal. \\
\addlinespace
Combined DAC \& $\text{H}_2$ Restriction & DAC and hydrogen-for-power disabled. \\
\addlinespace
Combined DAC, $\text{H}_2$ \& Transmission Restriction & DAC and hydrogen-for-power disabled; network expansion capped at $1.5\times$ present volume. \\
\bottomrule
\end{tabularx}

\par\smallskip
{\scriptsize A hydrogen-only restriction was also run but is not reported because hydrogen-fuelled generation is not cost-optimal in the central pathway and produces identical results.\par}
\end{minipage}%
\hfill
\begin{minipage}[t]{0.48\linewidth}
\textbf{Table~2 $|$ EV flexibility tiers.} $X \in [10,30,50,70,100]$.
\par\smallskip
\begin{tabularx}{\linewidth}{>{\raggedright\arraybackslash}p{2.15cm} X}
\toprule
\textbf{EV flexibility tier} & \textbf{Description} \\
\midrule
No Flexibility (Baseline) & Immediate charging upon connection; no demand-side management. \\
\addlinespace
$X\%$ EV Flexibility & $X\%$ of aggregate battery and charging-link capacity available for unidirectional smart charging. \\
\addlinespace
$X\%$ EV Flexibility + V2G & As above, with V2G availability of 8\% (2025), 15\% (2030), 35\% (2040) and 80\% (2050). \\
\bottomrule
\end{tabularx}
\end{minipage}
\end{table}

\FloatBarrier
\section {Results}

\subsection*{Smart EV charging tracks renewable surplus and cuts European system costs}

Flexible charging reshapes when Europe's EV fleet draws power (Fig.~1a). Under inflexible charging in 2050, aggregate European charging peaks in the late afternoon. With full participation in flexible charging, the peak moves to the middle of the day, tracking solar output, with a smaller rise overnight. With V2G, the midday peak is larger and vehicles discharge in the evening, but peak discharge is under a tenth of peak charging. Bidirectional capability therefore contributes a small volume of energy at well-targeted times rather than acting as a large store.

The European average conceals large differences between systems. For example, the average charging profile in wind-dominated Ireland shows that 34\% of flexible charging occurs between 22:00 and 06:00, whereas in solar-dominated Greece the cost-optimal window falls around midday, with only 6\% overnight (Appendix Fig.~3). The optimal profile also changes over the transition and within the year. A static overnight time-of-use tariff, the dominant form today, would therefore be poorly aligned with varying system needs.

During our modelled two-week winter scarcity window, wind and solar output are low across Europe (Appendix Fig.~1), so there is little surplus for flexible charging to follow. Instead, the fleet supports the system by moving demand away from the tightest hours: at full participation, flexible charging is roughly 169 GW below inflexible charging at the 16:00 peak, and V2G export is close to zero (Fig.~1b). Over the event as a whole, the fleet is not a net source of energy at any participation level, because energy exported must be recharged within the scarcity window to meet drivers' daily needs. Its contribution to adequacy is therefore mainly as a large controllable load. At lower participation, however, V2G plays a much more active role (Fig.~1c,d), which we return to below in examining how its value changes with smart charging participation.

\begin{figure}[H]
    \centering
    \includegraphics[width = 0.9\textwidth]{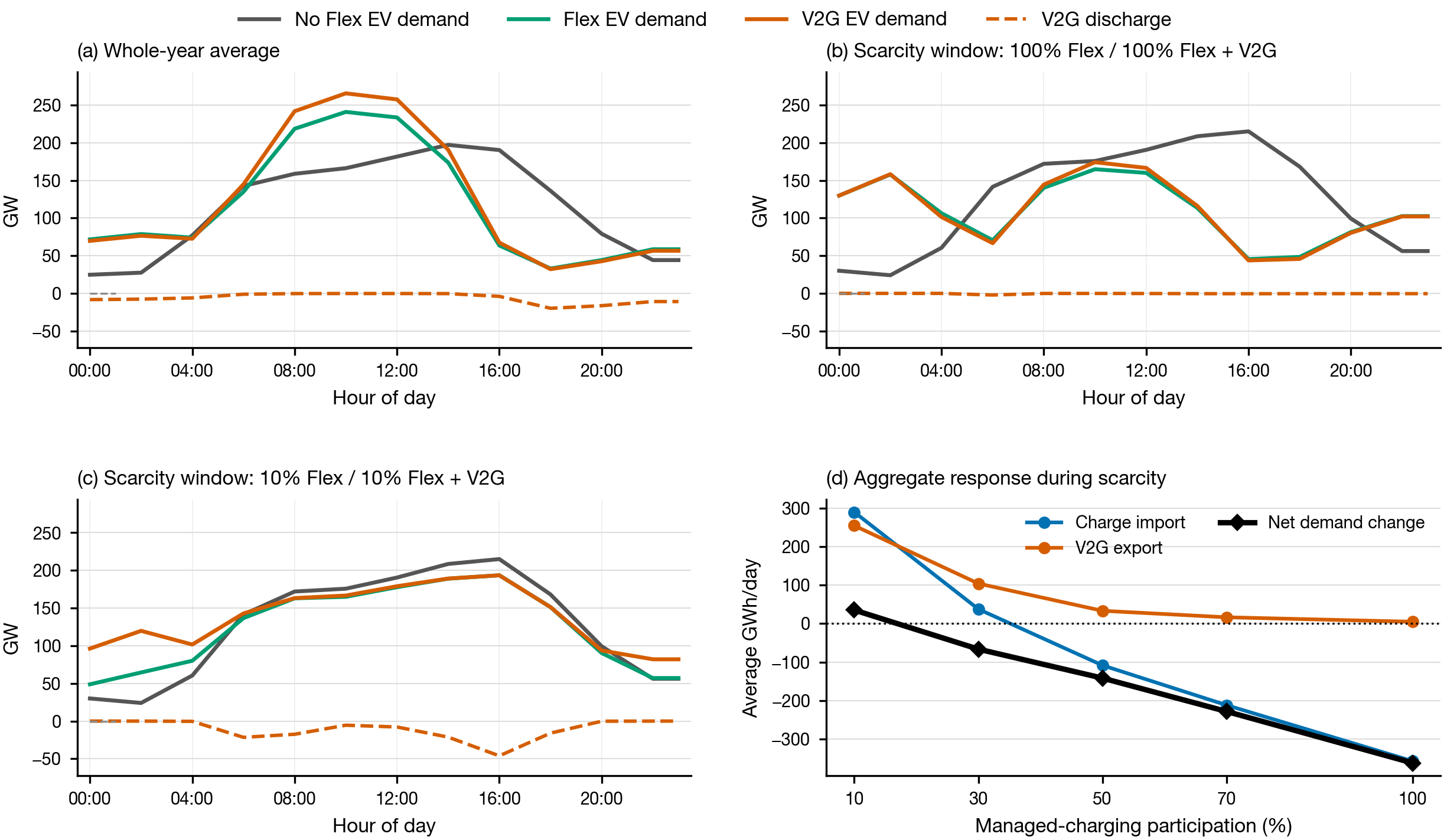}
    \begin{minipage}{\textwidth}\small
    \textbf{Fig.~1 $|$ Flexible charging follows renewable surplus and acts as a controllable load during scarcity.} Average diurnal profile of European EV charging demand and V2G discharge in the central 2050 pathway under inflexible charging, smart charging and smart charging with V2G: \textbf{a}, whole year, 100\% participation; \textbf{b}, two-week scarcity window, 100\% participation; \textbf{c}, two-week scarcity window, 10\% participation. Positive values are charging; negative values are discharge to the grid. \textbf{d}, Average daily response of the V2G fleet during the scarcity window by smart charging participation: change in charging relative to inflexible charging, V2G export, and net change in EV demand (charging change minus export).
    \end{minipage}
\end{figure}

\newpage

These operating patterns underpin the system value of flexibility. Relative to inflexible charging, full smart charging participation reduces annualised European system costs by 0.9\% in 2030, 2.2\% in 2040 and 3.7\% (€17 billion) in 2050; adding V2G raises the 2050 saving to 3.8\% (€17.5 billion) (Fig.~2a). Treating each model year as representative of its decade, cumulative savings over 2025--2050 are €260 billion for smart charging and €285 billion with V2G (undiscounted). The 2050 saving lies within the 2.2--4.5\% range found in European-scale analysis that also optimises charging infrastructure \citep{Sanvito_2026}.

What flexibility displaces changes over the transition (Fig.~2b--g; Appendix Fig.~4). In 2030, it reduces the output of existing dispatchable plants by 25\% without reducing its capacity, and around half of the saving comes from avoided capacity at the interface between the transmission and low-voltage networks, as charging moves away from the local peak. By 2040, avoided stationary storage and transmission investment are the main sources of value. Transmission is reallocated rather than uniformly reduced, with the largest reductions on the France--Germany and Benelux--Germany interfaces (Appendix Fig.~8). By 2050, flexibility also displaces firm capacity, reducing dispatchable capacity by up to 20\% (83 GW), mainly open-cycle gas turbines. It also brings rooftop solar deployment forward by roughly a decade, because flexible charging and rooftop solar both sit on the low-voltage side of the grid, so rooftop output can be used locally without drawing on distribution network capacity (Appendix Fig.~5), consistent with high-resolution European evidence on distributed solar \citep{Rahdan_2024,ReveronBaecker_Candas_2022}.

\begin{figure}[H]
    \centering
    \includegraphics[width=\textwidth]{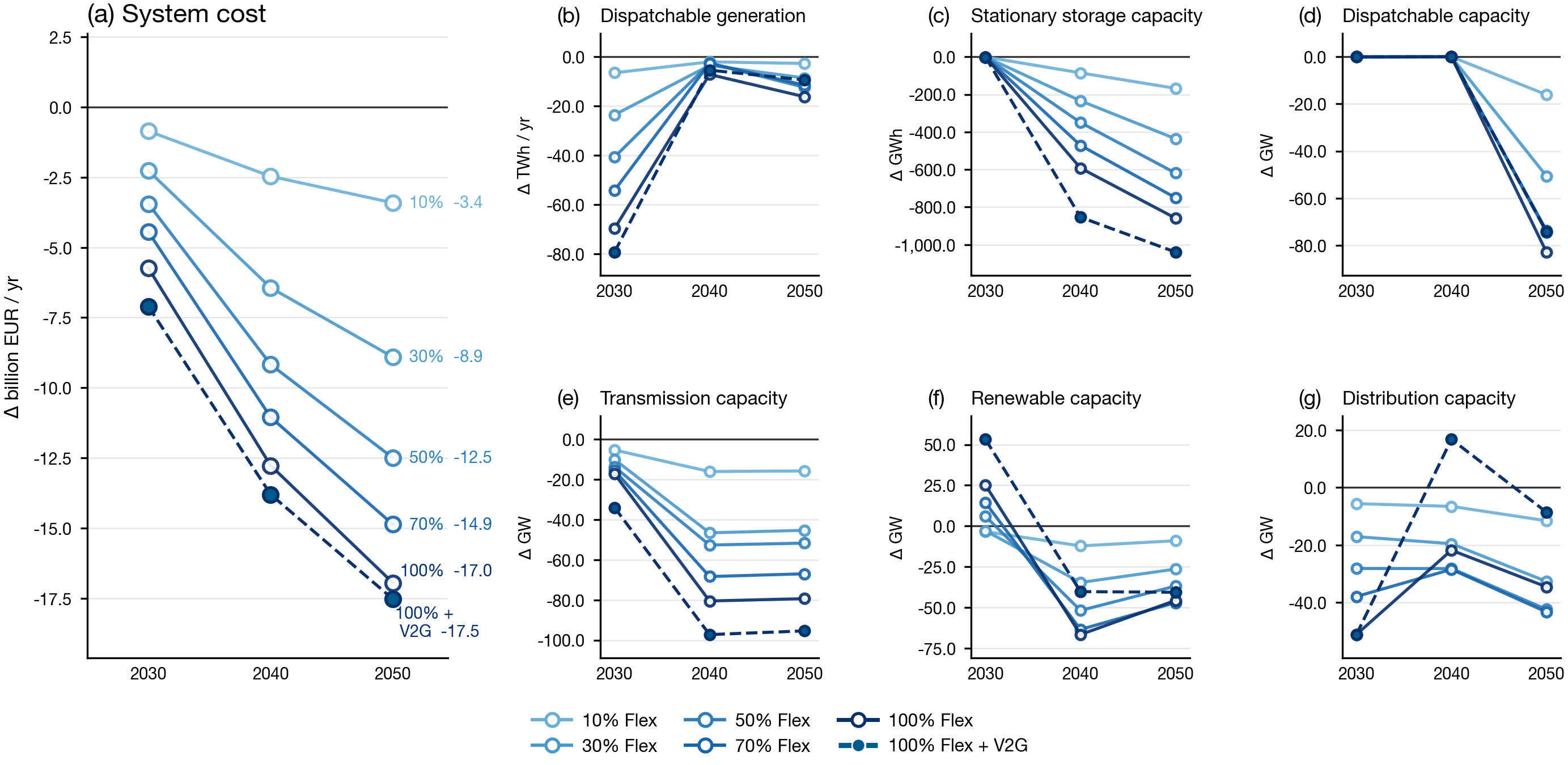}
    \par\medskip
    \begin{minipage}{\textwidth}\small
    \textbf{Fig.~2 $|$ What EV flexibility displaces changes over the transition.} Change relative to inflexible charging in the central pathway, 2025--2050, for 10, 30, 50, 70 and 100\% smart charging participation and for 100\% participation with V2G: \textbf{a}, annual system cost; \textbf{b}, dispatchable generation; \textbf{c}, stationary storage capacity; \textbf{d}, dispatchable capacity; \textbf{e}, transmission capacity; \textbf{f}, renewable capacity; \textbf{g}, distribution capacity. Negative values indicate reductions.
    \end{minipage}
\end{figure}

Beyond avoided investment, flexibility improves how the system operates at both extremes of supply. In surplus periods, it reduces renewable curtailment for every technology in every modelled year, most strongly for solar (Appendix Fig.~6). In scarcity periods, it sharply reduces the highest marginal prices while leaving average prices largely unchanged after 2030 (Appendix Fig.~7). By then, the marginal unit in most hours is storage or flexible demand bidding at the opportunity cost of stored energy rather than gas, so flexibility acts on the scarcity tail rather than the average \citep{Brown_2025,Bottger_Hartel_2022}.

\subsection*{Smart EV charging savings grow with every participant, while V2G adds most value per vehicle where participation is low}

Smart charging participation shapes both the scale of these savings and the value of V2G, but in opposite directions: the more of the fleet that takes part, the larger the savings from smart charging, and the smaller the additional value of V2G. Savings from smart charging rise with participation in every model year, reaching €17 billion per year at full participation in 2050 (Fig. ~2a). The increments diminish after 2030 (in 2050 the first 30\% of the fleet delivers €8.9 billion, about half of the total) but savings are still rising at full participation, with no plateau within the modelled range. This differs from studies in which savings level off after the first tranche of participants \citep{Franken_2025}. In our formulation, participation scales both the shiftable battery energy and the charging power available for optimisation, so each additional participant adds a similar quantity of flexibility, and the storage, network and firm capacity it can displace is not exhausted within the modelled range, although each increment is worth less.

The incremental value of V2G behaves differently, falling both with participation and over the transition (Fig.~3). Relative to a matched smart charging scenario, the additional annual saving per V2G-capable vehicle falls steeply with participation in every year: in 2030, from €605 at 10\% participation to €101 at full participation; in 2050, from €185 to €2 (Fig.~3a). Part of the high value at low participation reflects a small denominator, with few V2G vehicles sharing the saving, but the total increment also falls: in 2050, from €4.4 billion per year at 10\% participation to €0.6 billion at full participation (Fig.~3d). The decomposition shows why (Fig.~3b--d). In 2030, V2G adds modest savings across operating and capital costs. From 2040, avoided stationary-storage investment is the dominant source of additional value, but it shrinks as participation rises, because widespread smart charging already displaces most of the storage that V2G would otherwise replace. The storage savings that remain are partly offset by higher generation and distribution investment, so storage displacement translates into ever smaller net savings as participation rises. V2G discharge per vehicle declines in parallel (Appendix Fig.~9), consistent with previous studies \citep{owens2022can}.

The fleet's charging and V2G profiles during the prolonged scarcity window, when the system most needs balancing, show how this decline plays out in operation. At 10\% participation, V2G-capable vehicles charge in the less constrained hours of each day and export in the tightest, cycling intensively (Fig.~1c); as participation rises, export falls and reduced charging increasingly dominates the fleet's response (Fig.~1d). V2G adds balancing capability to each vehicle. When few vehicles are flexible, that capability is valuable and used heavily; when the whole fleet is a shiftable load, the same balancing is achieved more cheaply by moving charging, which avoids V2G's round-trip losses. The value of V2G during scarcity is therefore conditional on how much smart charging is already available; at low participation, our results match the active V2G operation during winter scarcity found elsewhere \citep{Sanvito_2026}.

\begin{figure}[H]
    \centering
    \includegraphics[width=0.9\textwidth]{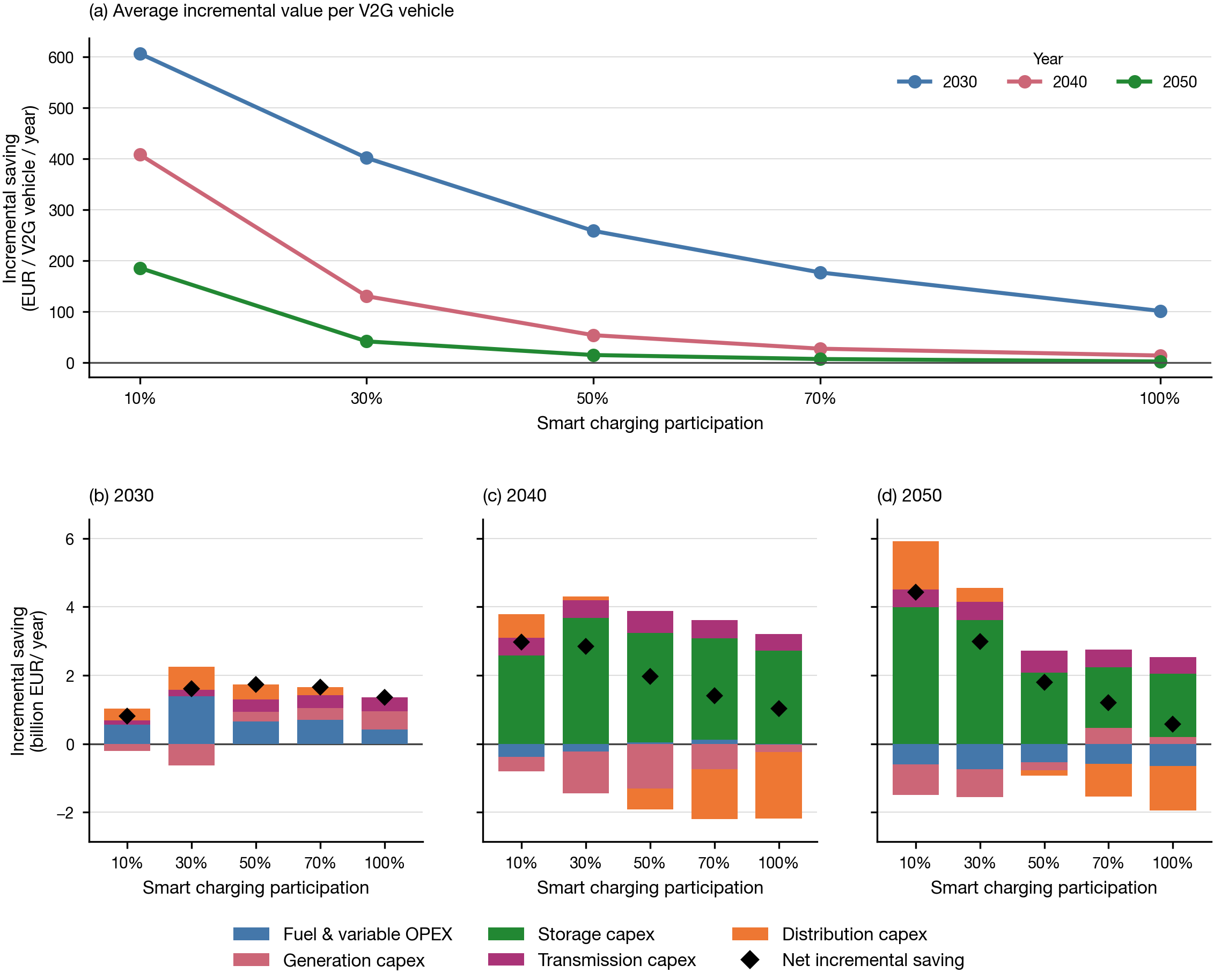}
    \par\medskip
    \begin{minipage}{\textwidth}\small
    \textbf{Fig.~3 $|$ V2G adds most where few vehicles smart-charge.} Incremental value of V2G relative to the matched smart charging scenario, by participation level and year. \textbf{a}, Average additional annual system-cost saving per equivalent V2G-capable vehicle. \textbf{b--d}, Decomposition of the incremental saving into operating and capital cost components for 2030 (\textbf{b}), 2040 (\textbf{c}) and 2050 (\textbf{d}). Positive values are avoided costs and negative values additional expenditure; black diamonds show net incremental savings. Equivalent vehicle counts are calculated from aggregate nominal V2G power and the assumed per-vehicle charging rate.
    \end{minipage}
\end{figure}

\subsection*{When supply-side infrastructure falls short, EV flexibility grows in value and V2G’s value rises more than fivefold}

Our results so far have assumed, like most modelling exercises, that Europe can build the transmission, hydrogen-fuelled generation and carbon removal technology its decarbonisation pathway calls for. We now test what happens when it does not. Flexibility reduces system costs in every supply-side future, but its value does not rise uniformly as options are removed (Fig.~4; Appendix Fig.~10). Restricting cross-border transmission expansion alone changes the value of flexibility only marginally. Flexibility does reduce cross-border transmission investment in the central pathway (Fig.~2e), but it appears to be mainly the share used to move short-lived surpluses between regions; most remaining transmission moves energy over longer periods, which flexibility cannot replicate. Higher spatial resolution -- our model has roughly one node per country -- may capture congestion within countries and on distribution networks to reveal a stronger interaction. Restricting carbon removal and hydrogen-fuelled generation has a much larger effect: when both are restricted, the 2050 saving from smart charging almost doubles, from €17 billion to €32.5 billion. With transmission also constrained, the 2050 saving from smart charging is approximately 5.7\%, compared to 3.7\% in the central pathway (Fig.~4).

\begin{figure}[H]
    \centering
    \includegraphics[width=0.9\textwidth]{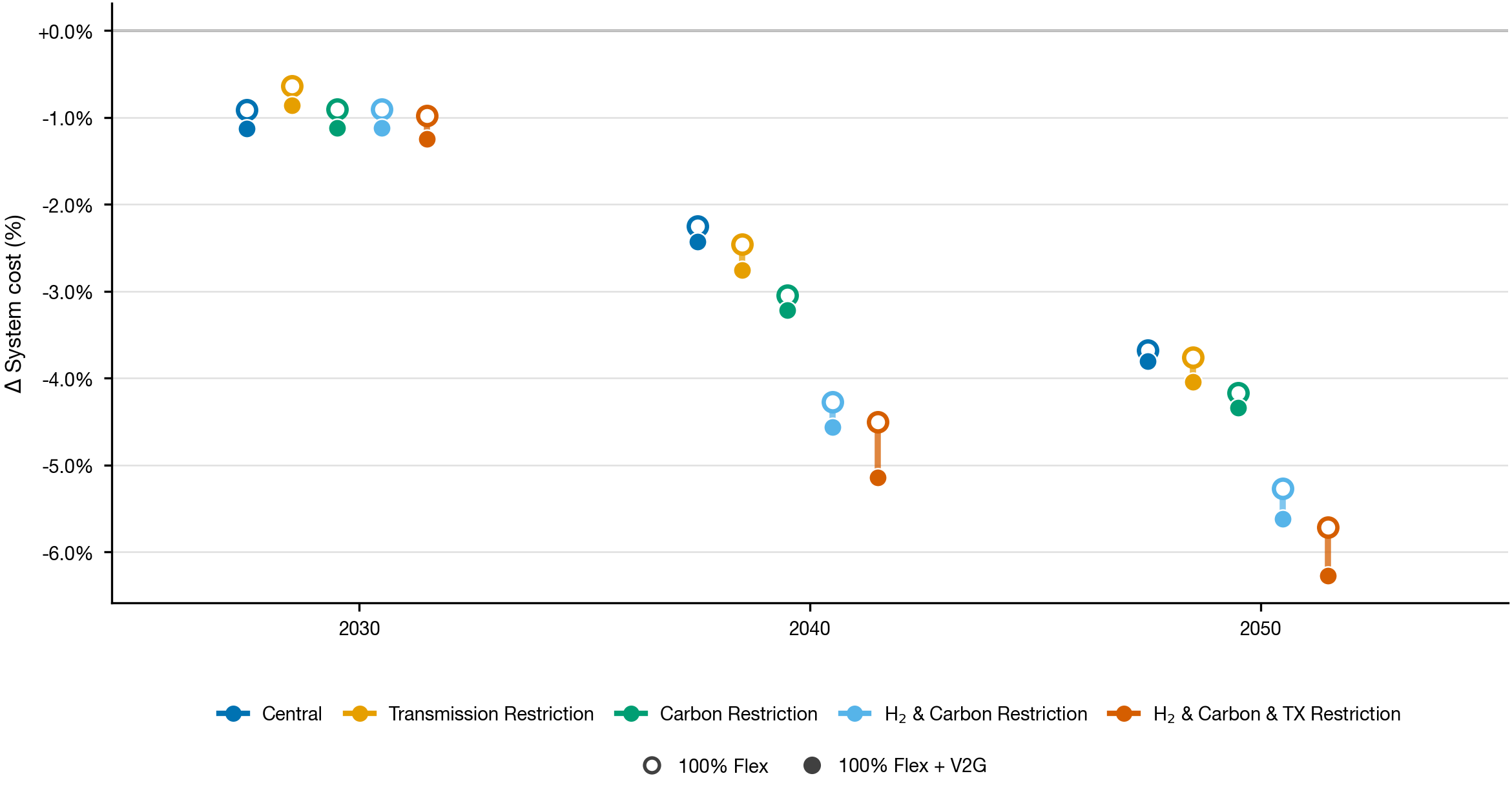}
    \par\medskip
    \begin{minipage}{\textwidth}\small
    \textbf{Fig.~4 $|$ EV flexibility lowers system costs in every supply-side future.} Change in annual system cost from 100\% smart charging (open markers) and 100\% smart charging with V2G (filled markers) relative to inflexible charging within each supply-side pathway, for 2030, 2040 and 2050. Negative values indicate savings.
    \end{minipage}
\end{figure}
 
The reason is that flexibility displaces whichever balancing resource is marginal, and that resource depends on what else the system can build (Fig.~5). In the central pathway, hydrogen-fuelled generation is not cost-optimal, so restricting hydrogen alone has no effect. DAC allows residual emissions from gas-fired balancing to be offset, and full smart charging displaces about 860 GWh of stationary batteries and 83 GW of dispatchable fossil capacity. Without DAC, the system builds 320 GW of hydrogen turbines instead. Flexibility then displaces 102 GW of them, together with substantial hydrogen storage, while battery displacement falls to 550 GWh and fossil-capacity displacement to 17 GW. Without either DAC or hydrogen-fuelled generation, the system relies on stationary batteries, fossil firm capacity and transmission. Inflexible-charging battery requirements rise to about 1.6 TWh, of which flexibility displaces 1.15 TWh, alongside 65 GW of fossil capacity. The consequences of delayed hydrogen therefore depend on whether carbon removal is also delayed, and the combined effect of supply-side delays cannot be inferred from each delay in isolation.

\begin{figure}[H]
    \centering
    \includegraphics[width=\textwidth]{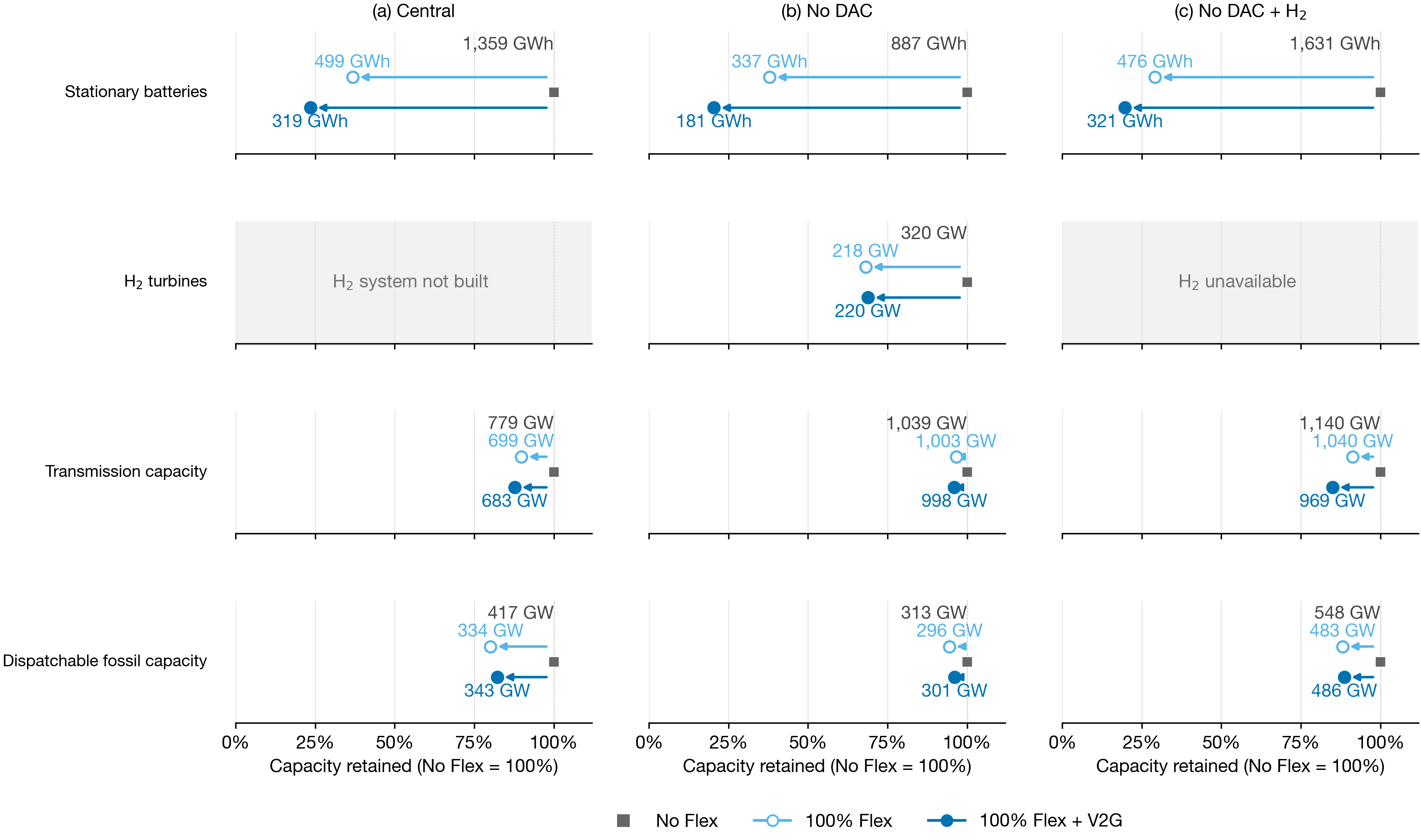}
    \par\medskip
    \begin{minipage}{\textwidth}\small
    \textbf{Fig.~5 $|$ Flexibility displaces whichever balancing resource is marginal.} Balancing capacity retained in 2050 under 100\% smart charging (open markers) and 100\% smart charging with V2G (filled markers), as a share of the inflexible-charging system (squares, 100\%), for \textbf{a}, the central pathway; \textbf{b}, no DAC; \textbf{c}, no DAC or hydrogen-fuelled generation. Rows show stationary battery energy, hydrogen-turbine capacity, cross-border transmission capacity and dispatchable fossil capacity; labels give absolute values. Arrows indicate changes relative to inflexible charging.
    \end{minipage}
\end{figure}
 
These shifts determine the additional value of V2G (Fig.~6). At full smart charging participation in 2050, V2G adds €0.6 billion in savings per year in the central pathway and a similar amount without DAC, where hydrogen turbines rather than batteries provide firm low-carbon balancing. When hydrogen-fuelled generation is also unavailable, the system leans on stationary storage again, and the V2G increment rises to €2 billion per year, with increased transmission savings providing the main additional positive contribution. With transmission also constrained, it reaches €3.2 billion per year, more than five times its central value at full smart charging participation, driven predominantly by avoided storage investment. Because constrained pathways are evaluated only at this endpoint, these results do not establish how restrictions change the participation-dependent decline observed in the central pathway. However, they do show that bidirectional capability is worth little where a firm low-carbon alternative exists, and substantially more where it does not.

\begin{figure}[H]
    \centering
    \includegraphics[width=\textwidth]{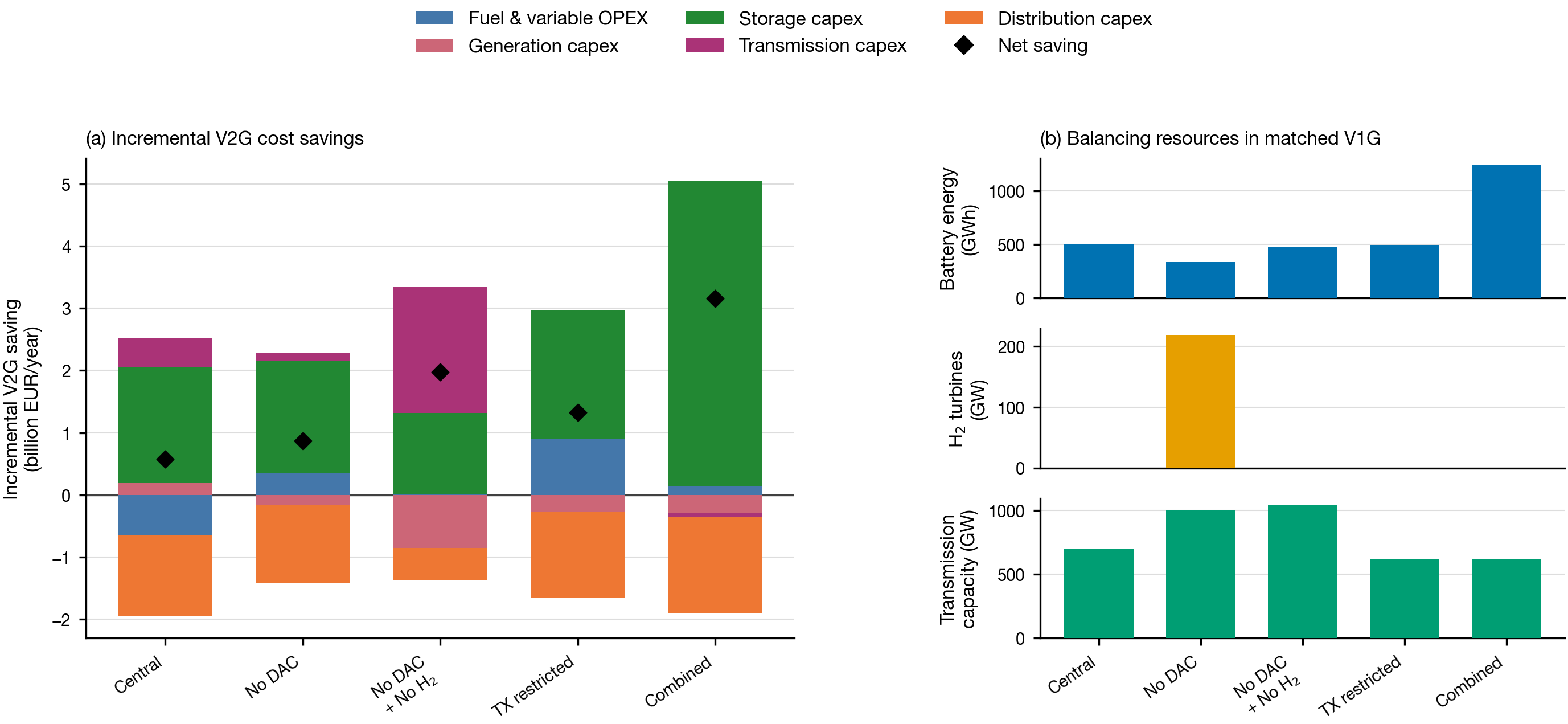}
    \par\medskip
    \begin{minipage}{\textwidth}\small
    \textbf{Fig.~6 $|$ When supply-side infrastructure falls short, V2G's value rises more than fivefold.} \textbf{a}, Additional annual system-cost saving in 2050 from enabling V2G relative to 100\% smart charging, by supply-side future and cost component. Positive values are avoided costs and negative values additional expenditure; diamonds show net savings. \textbf{b}, Stationary battery energy, hydrogen-turbine and transmission capacity in the corresponding smart-charging-only systems.
    \end{minipage}
\end{figure}

\section{Discussion}

Europe's decarbonisation plans rest on infrastructure that is proving hard to deliver. Cross-border projects are running late, low-carbon hydrogen remains far behind announced ambitions, and carbon storage is starting from almost nothing. Our results suggest that the EV fleet offers a partial hedge against these risks that requires no large capital projects or new permitting: the vehicles are being adopted, the storage resource is modular and distributed, and its flexibility grows with every additional participant. Smart charging lowers system costs in every supply-side future we test, with savings that shift from operating costs in the near term to avoided storage, network and firm-capacity investment later in the transition. It is a no-regret option.

V2G is different in kind. Its system value beyond smart charging is modest where Europe delivers a firm low-carbon balancing option, but more than triples when hydrogen-fuelled generation and carbon removal are both unavailable, and rises more than fivefold when transmission is also constrained. This complements evidence that V2G value depends on solar prevalence and grid expansion \citep{Sanvito_2026}: we show that it also depends on whether firm low-carbon alternatives materialise. The conditions under which V2G is most valuable to the system are those under which other infrastructure is late. Its value may also be larger than our system-level figures suggest. Our one-node-per-country resolution cannot capture local network constraints that distributed export could relieve. Furthermore, the private value of V2G to households can exceed its system value, particularly when paired with rooftop solar or with tariffs that reward export; at European scale, V2G market revenues have been estimated to exceed its system cost saving \citep{Sanvito_2026}.

Whether V2G can serve as an adequacy resource remains open. In our scarcity event, V2G export is substantial only while few vehicles smart-charge; at high participation, adequacy comes almost entirely from withdrawing charging, which favours managed charging models. Net V2G export is limited by the operational requirement that the managed fleet reaches at least 80\% state of charge by 07:00 each day, which prevents energy being carried over between days. For V2G to supply energy through such events, vehicles would need to hold charge in reserve beyond drivers' mobility needs, which our daily state of charge requirements do not permit. What availability or capacity payments would incentivise this behaviour, and whether it would be cheaper than the stationary storage or firm capacity it replaces, is an important question for future research.

These results bear directly on system planning. Planning studies that assume little EV demand response will meet the residual need for flexibility on paper with stationary storage and firm capacity, and so plan a costlier system than is needed. In our central 2050 pathway, inflexible charging requires about 1,350 GWh of stationary batteries, against 500 GWh with full smart charging. However, in the input data for ENTSO-E's 2025 European Resource Adequacy Assessment, only 12 regions assume any implicit demand response for EV charging, and only two reach 30\% participation by 2030 \citep{entsoe2025eraaData}. Planning should also stress-test against supply-side delivery failure rather than assume it away: the value of flexibility, and especially of V2G, depends on combinations of delays that cannot be inferred one at a time. National Flexibility Needs Assessments, and the EU-wide assessment to follow, are a natural place to test a range of EV participation levels and supply-side futures together.

Realising these savings depends on price signals reaching vehicles. The cost-optimal charging profile follows local surplus, overnight in wind-dominated systems and around midday in solar-dominated ones, and it moves as the generation mix evolves. Static, nationally uniform time-of-use tariffs cannot track it. Dynamic or managed tariffs, in which a retailer or aggregator optimises charging against wholesale and network signals, are likely to deliver more value. Network charges that reflect local conditions would allow the distribution-level savings identified here to be passed through, and network planning should treat flexible demand as an alternative to build, co-optimising it with distributed generation and network capacity rather than forecasting load and building to meet it.

Market design also needs to reward the adequacy that flexibility provides. Much of its value comes from removing the scarcity hours on which peaking plant and storage rely to recover their costs, so energy prices alone will understate it \citep{Brown_2025,Antweiler_Musgens_2025}. Instruments that decouple average prices from gas costs and instruments that remunerate flexibility are therefore complements rather than substitutes. In the near term, by cutting output from dispatchable plants (mainly gas-fired) by 25\% in 2030, flexibility also reduces exposure to gas price shocks.

As system costs are ultimately recovered from consumers, these savings would, in principle, lower bills. Our 2050 estimate of smart charging savings is equivalent to roughly €70 per household per year across the modelled countries if passed through in full \citep{Eurostat_households}. Its distribution is outside the scope of this study. Owners of flexible vehicles would capture part of it through lower charging costs, while avoided network and generation investment would lower costs recovered from all consumers. How the saving is shared will depend on tariff and network-charge design.

Several limitations qualify these findings (see also Methods). V2G charger costs and battery degradation are not costed, so system-level V2G values are upper bounds. Including them would reduce V2G value, particularly at high participation, where the per-vehicle increment is smallest \citep{Sanvito_2026}; testing whether V2G remains cost-effective once charger costs are included, especially in the constrained futures, would build on this further. The model uses a single weather year with a stylised two-week scarcity event, two-hourly resolution and one node per country; these choices are each likely to understate local flexibility needs. Distribution networks are represented as an aggregated interface which misses local congestion that flexibility could relieve, but also allows rooftop generation and EV charging on different feeders to net within a national node. It may therefore overstate avoided distribution capacity and the associated savings; with the net effect on flexibility value uncertain. Supply-side delays are represented as stylised capacity restrictions rather than explicit delivery processes. Even so, the central conclusion is robust across the futures we test: smart charging should be planned for as core infrastructure, while the case for V2G may rest on how much confidence planners have in delivering the supply-side alternatives.

\section{Methods}

\subsection{Model Architecture \& Scope}
We model the European energy transition through 2025 to 2050 using PyPSA-Eur-Flex, a sector-coupled linear cost-optimisation framework built on PyPSA-Eur (v2025.07.0) \citep{Horsch_2018}. The model optimisation problem is formulated via PyPSA \citep{PyPSA} and linopy \citep{linopy} and solved using Gurobi \citep{gurobi}. Investment and dispatch are co-optimised across power, low-temperature heating, and land transport, while industry, aviation, and shipping enter as exogenous electricity demand. The spatial domain covers 39 European nodes (approximately 1 node per country plus 5 non-contiguous island connectors) and 1 continental import node. The spatial scope covers the European Union excluding Cyprus and Malta, together with Albania, Bosnia and Herzegovina, Kosovo, Montenegro, North Macedonia, Norway, Serbia, Switzerland and the United Kingdom. Existing thermal generation and the existing transmission network (AC lines at 220\,kV and above, from OpenStreetMap) form the base network, from which the model optimises transmission expansion, new generation and storage capacity, and dispatch across all modelled sectors.  Operations are simulated at a two-hour temporal resolution (4,380 snapshots per year) using ERA5 reanalysis and SARAH-3 solar weather data from reference year 2019.

Capacity-expansion results for high-renewable systems are sensitive to the choice of weather year, and planning on a single year can understate adequacy needs \citep{zeyringer2018designing,hilbers2019importance}. To evaluate system performance under extreme weather conditions, wind and solar capacity factors are multiplied by 0.3 and 0.5, respectively, during a synthetic two-week winter scarcity window (Appendix Fig.~1). The two-week window is chosen as the continuous two-week period of highest demand from December--February (inclusive), which in our configuration falls between 18--31 January. The duration and coverage of the scarcity is motivated by observed European VRE droughts, which can affect multiple countries simultaneously and contain periods of particularly low renewable availability lasting several days to two or three weeks \citep{kittel2026long}. Capacity expansion is solved using myopic foresight across four sequential horizon years (2025, 2030, 2040, and 2050), where 2025 acts as a historical dispatch-only benchmark and subsequent decades build upon prior infrastructure stock.

\subsection{Carbon budget and sequestration constraints}

A system-wide CO₂ emissions constraint is imposed in each modelled year. Table 3 shows the emissions cap, defined as a fraction of 1990 emissions across the modelled sectors. The constraint covers emissions from electricity generation, non-electric road and rail transport, and residential and services heating. Emissions from industry, industrial processes, aviation, shipping and agriculture are excluded, as these sectors are treated only as exogenous demands. In addition, annual CO₂ sequestration through direct air capture (DAC) is constrained by horizon-specific limits informed by European Commission \citep{jrc2023ccus}.

\begin{table*}[htbp]
\centering
\textbf{Table~3 $|$ Emissions caps and carbon sequestration limits by model year.}
\par\smallskip
\begin{tabularx}{0.65\linewidth}{XXX}
\toprule
\textbf{Year} & \textbf{CO₂ cap (\% of 1990)} & \textbf{Sequestration limit (MtCO$_2$/yr)} \\
\midrule
2025 & 64.8 & 0 \\
\addlinespace
2030 & 45.0 & 50 \\
\addlinespace
2040 & 10.0 & 280 \\
\addlinespace
2050 & 5.0 & 450 \\
\bottomrule
\end{tabularx}
\label{tab:carbon_constraints}
\end{table*}

\subsection{EV Fleet}

Land-transport demand and EV operation follow the standard PyPSA-Eur sector-coupling formulation \citep{Horsch_2018}. Annual road and non-electric rail transport demand is derived from national energy balances and converted to a common transport-service demand. In our scenarios, the share of land transport served by battery-electric vehicles increases from 15\% in 2025 to 30\% in 2030, 70\% in 2040 and 100\% in 2050. The temporal profile of transport demand follows weekly road-traffic patterns derived from German Federal Highway Research Institute (BASt) traffic counts and mapped to the local time of each modelled country. These assumptions follow the standard PyPSA-Eur transport representation.\footnote{\url{https://pypsa-eur.readthedocs.io/en/latest/design/transport/}}

EV batteries are represented as aggregated storage at each node. Charging availability varies through time according to a passenger-car traffic profile, with a greater proportion of the fleet assumed to be plugged in when road traffic is low. This availability profile constrains the charging power available in each model snapshot. Flexible EVs are additionally subject to a daily state-of-charge constraint requiring the aggregate flexible battery fleet to reach at least 80\% state of charge by 07:00 local time, preventing the fleet from acting as unconstrained seasonal storage. These parameters are derived from user preferences determined via real world trials of automated electric vehicle charging \citep{metcalfe2026ai}.

EV-flexibility participation is implemented by scaling the aggregate battery energy, charging-link capacity and transport demand available for demand-side management. A scenario with $X\%$ participation therefore assigns $X\%$ of the modelled EV fleet's electricity demand and battery capacity to flexible charging, while the remaining demand is met through inflexible charging. Total mobility demand remains unchanged across scenarios. Participation should therefore be interpreted as the proportion of the aggregate EV fleet available for flexible charging, rather than an explicit representation of individual participating vehicles.

For V2G, an additional bidirectional link allows energy stored in the EV fleet to be exported to the low-voltage electricity system. The nominal power of this link is  scaled by the managed-fleet share and the year-specific V2G availability factor, and is further constrained by the same time-varying vehicle-availability profile. The model does not represent a separate V2G vehicle cohort or a distinct battery-energy and state-of-charge balance for that cohort: V2G exports draw on the shared managed-EV store. Thus, V2G results represent system operation under a pooled-storage assumption and do not resolve which vehicles provide the exported energy. Charging and discharging efficiencies are both 90\% and V2G charger investment costs and battery degradation costs are not included. EVs are represented using per-vehicle parameter values of  80 kWh battery \citep{hasselwander2025will} and an 11 kW charging rate. EV charging and discharging connect at the low-voltage bus of each node, behind an extendable link to the transmission level whose annualised cost represents distribution-network reinforcement.

The total EV fleet size and the availability of V2G capability are specified exogenously, while the share of EVs participating in managed charging is varied across scenarios. Appendix Fig.~2 shows how the composition and size of the flexible EV fleet change across model years and participation levels. The underlying transport-demand, vehicle-availability and EV-storage formulation is inherited from PyPSA-Eur; our experimental modifications concern the assumed levels of flexible battery participation, EV charging constraints, V2G availability and scaling parameters and the supply-side scenarios described below.

\subsection{Supply-side scenarios}
Each EV flexibility tier is applied to the central pathway; the four alternative supply-side futures are run only at the inflexible baseline and 100\% participation, with and without V2G (Tables~1 and~2). In the central pathway, transmission, distribution,  hydrogen-fuelled generation and DAC can be built whenever cost-optimal, subject to the sequestration limits in Table~3. The transmission restriction limits total AC-line and DC-link capacity-distance volume to 1.5 times that of the 2025 network. The DAC restriction disables DAC as an investable technology. The hydrogen restriction removes hydrogen turbines and fuel cells, but not electrolysis or hydrogen use elsewhere. Electrolyser deployment is bounded by exogenous caps that are near zero in 2025 and 2030, so hydrogen-fuelled generation is available only from 2040. A hydrogen-only restriction produced results identical to the central case, because hydrogen-fuelled generation is not cost-optimal there, and is not reported separately.

\subsection{Transmission-distribution interface and constraints}
To represent the transmission-distribution interface, each AC network node is connected to a local low-voltage (LV) bus via a bi-directional extendable link. Regular electricity demand, EV charging and V2G, heat pumps, resistive heaters, micro-CHP, rooftop PV and home batteries are connected to the LV bus (to model connection at the distribution layer as opposed to transmission). Consequently, local demand and generation can net behind the interface at each node, reducing the import or export requirement. The model does not permit energy to net between LV buses without flowing through the AC network. 

\subsection{Evaluation and metrics}
All results are reported as paired differences between a flexibility scenario and the inflexible-charging baseline in the same supply-side scenario and model year. As demand, weather and emissions constraints are identical within each pair, differences are attributable to the operational freedom given to the vehicle fleet.

System cost is total annualised cost, decomposed into operational expenditure and annualised capital costs for generation, storage, transmission and distribution. Cumulative savings over 2025--2050 treat each model year as representative of its decade and are not discounted. The incremental value of V2G is the difference in system cost between a V2G scenario and the smart charging scenario with the same participation. Equivalent V2G-capable vehicles are aggregate nominal V2G power divided by an assumed per-vehicle charging rate of 11 kW. Marginal prices are load-weighted averages of nodal prices across AC buses, and are model-implied shadow prices rather than forecasts of wholesale prices. Transmission results are reported differences in optimised capacity in a given model year. Dispatchable generation includes coal, CCGT, OCGT, hydrogen fuel cells and turbines, lignite and biomass combined heat and power (CHP). Household numbers (see Discussion) are taken from Eurostat for the latest available year (2025 for most countries; 2019 for the United Kingdom and 2020 for Montenegro) \citep{Eurostat_households}; Switzerland, Albania and Kosovo, for which no data are available, account for around 2\% of households and are excluded.

To characterise implicit demand response (iDSR) for EV charging in current European adequacy planning, we used the iDSR ratio data from the ENTSO-E 2025 European Resource Adequacy Assessment (ERAA) modelling data (\verb|idsr_ratio.csv|) \citep{entsoe2025eraaData}. In the ERAA, EV charging is accounted for exogenously in gross demand profiles \citep{entsoe2025eraaNote}. The price-sensitive part, estimated by TSOs for each study zone and target year, is modelled as a flexible resource while the remainder is kept as fixed load. We took the field “Ratio of price-sensitive consumer – EVs” as this share. For 2030, 12 of the 52 market nodes in the file have a non-zero ratio (AT00, BE00, CH00, DE00, EE00, FI00, FR00, GR00, GR03, HU00, MD00 and NL00); the other 40 treat all EV charging as non-responsive. Market nodes follow the ERAA zonal definition, so Greece appears as two nodes with identical values. The set also includes non-EU zones Switzerland and Moldova.

\subsection{Model limitations}
Several modelling choices bound the interpretation of our results beyond those noted in the Discussion. The model assumes perfect operational foresight within each year, including of the scarcity event, which allows the fleet to prepare for it, and myopic foresight across decades. EV flexibility assumes full automation and perfect aggregator coordination, omitting consumer behaviour and charging-access barriers. V2G is represented by an export link to the managed fleet’s shared battery store. Although aggregate energy balance is maintained, the model does not separate V2G-capable vehicles or their battery capacity. The framework assumes efficient locational pricing; under zonal or national European markets, flexibility responding to zonal signals may not deliver the network benefits identified here. DAC is the only carbon-removal option, with point-source carbon capture, biomass pathways and combined heat and power disabled, and hydrogen-fuelled generation is available only from 2040. The rooftop solar result depends on low-voltage connection assumptions and the imposed 25\% cap on rooftop potential. Finally, EV flexibility is evaluated in isolation from heat-pump flexibility and industrial demand response which may compete with or complement it.

\subsection{Use of AI}
AI tools (Claude, GPT) were used to aid with drafting, and assist in code development. The authors have reviewed and edited all content and take full responsibility for the results presented in this article. 

\section*{Data availability}
The datasets and results supporting the findings of this study will be made publicly available through a repository upon journal publication.
 
\section*{Code availability}
PyPSA-Eur-Flex and the scenario configurations will be made publicly available through a repository upon journal publication.

\printbibliography[title={References}]

@techreport{acer2024cct,
  author      = {{ACER}},
  title       = {Capacities for Cross-Zonal Electricity Trade and Congestion Management: Market Monitoring Report 2024},
  institution = {ACER},
  year        = {2024},
  url         = {https://www.acer.europa.eu}
}

@article{Odenweller_Ueckerdt_2025,
  author       = {Odenweller, A. and Ueckerdt, F.},
  year         = {2025},
  title        = {The green hydrogen ambition–implementation gap},
  journal      = {Nature Energy},
  volume  = {10},
  pages   = {110–123},
  doi     = {10.1038/s41560-024-01684-7}
}

@article{Brown_2018,
  author       = {Brown, T. and Schlachtberger, D. and Kies, A. and Schramm, S. and Greiner, M.},
  year         = {2018},
  title        = {Synergies of sector coupling and transmission reinforcement in a cost-optimised, highly renewable European energy system},
  journal      = {Energy},
  url          = {https://doi.org/10.1016/j.energy.2018.06.222}
}

@article{Brown_2025,
  author  = {Brown, Tom and Neumann, Fabian and Riepin, Iegor},
  year    = {2025},
  title   = {Price formation without fuel costs: The interaction of demand elasticity with storage bidding},
  journal = {Energy Economics},
  volume  = {147},
  pages   = {108483},
  doi     = {10.1016/j.eneco.2025.108483}
}

@article{Franken_2025,
  author       = {Franken, Lukas and Hackett, Andy and Lizana, Jesus and Riepin, Iegor and Jenkinson, Ryan and Lyden, Andrew and Yu, Lucy and Friedrich, Daniel},
  year         = {2025},
  title        = {Power system benefits of simultaneous domestic transport and heating demand flexibility in Great Britain’s energy transition},
  journal      = {Applied Energy},
  volume       = {377},
  pages        = {124522},
  doi          = {10.1016/j.apenergy.2024.124522},
  url          = {https://www.sciencedirect.com/science/article/pii/S0306261924012522}
}

@online{EC_2025_ICM,
  author       = {{European Commission}},
  year         = {2025},
  title        = {About industrial carbon management},
  url          = {https://climate.ec.europa.eu/eu-action/industrial-carbon-management/about-industrial-carbon-management_en},
  urldate      = {2025-08-19},
  organization = {Directorate-General for Climate Action (DG CLIMA)},
  note         = {Industrial Carbon Management (ICM) policy overview}
}

@article{Kempton_Tomic_2005,
  author       = {Kempton, Willett and Tomić, Jasna},
  year         = {2005},
  title        = {Vehicle-to-grid power fundamentals: Calculating capacity and net revenue},
  journal      = {Journal of Power Sources},
  volume       = {144},
  number       = {1},
  pages        = {268--279},
  doi          = {10.1016/j.jpowsour.2004.12.025},
  url          = {https://www.sciencedirect.com/science/article/pii/S037877530400827X}
}

@article{zeyringer2018designing,
  title     = {Designing low-carbon power systems for Great Britain in 2050 that are robust to the spatiotemporal and inter-annual variability of weather},
  author    = {Zeyringer, Marianne and Price, James and Fais, Birgit and Li, Pei-Hao and Sharp, Ed},
  journal   = {Nature Energy},
  volume    = {3},
  pages     = {395--403},
  year      = {2018},
  doi       = {10.1038/s41560-018-0128-x},
  publisher = {Nature Publishing Group}
}

@article{hilbers2019importance,
  title   = {Importance subsampling: improving power system planning under climate-based uncertainty},
  author  = {Hilbers, Adriaan P. and Brayshaw, David J. and Gandy, Axel},
  journal = {Applied Energy},
  volume  = {251},
  pages   = {113114},
  year    = {2019},
  doi     = {10.1016/j.apenergy.2019.04.110}
}

@article{Antweiler_Musgens_2025,
  author       = {Antweiler, Werner and M\"{u}sgens, Felix},
  year         = {2025},
  title        = {The new merit order: The viability of energy-only electricity markets with only intermittent renewable energy sources and grid-scale storage},
  journal      = {Energy Economics},
  volume       = {145},
  pages        = {108439},
  doi          = {10.1016/j.eneco.2025.108439},
}

@article{Bottger_Hartel_2022,
  author       = {B\"{o}ttger, Diana and H\"{a}rtel, Philipp},
  year         = {2022},
  title        = {On wholesale electricity prices and market values in a carbon-neutral energy system},
  journal      = {Energy Economics},
  volume       = {106},
  pages        = {105709},
  doi          = {10.1016/j.eneco.2021.105709}
}

@article{Sanvito_2026,
  author       = {Sanvito, Francesco and Lombardi, Francesco and Pfenninger-Lee, Stefan},
  year         = {2026},
  title        = {Coordinated planning of European charging infrastructure and energy system for optimal {V1G} and {V2G} deployment},
  journal      = {Nature Energy},
  doi          = {10.1038/s41560-026-02107-5},
}

@article{Mangipinto_2022,
  author       = {Mangipinto, Andrea and Lombardi, Francesco and Sanvito, Francesco Davide and Pavi\v{c}evi\'{c}, Matija and Quoilin, Sylvain and Colombo, Emanuela},
  year         = {2022},
  title        = {Impact of mass-scale deployment of electric vehicles and benefits of smart charging across all European countries},
  journal      = {Applied Energy},
  volume       = {312},
  pages        = {118676},
  doi          = {10.1016/j.apenergy.2022.118676}
}

@article{Hvidsten_2025,
  author       = {Hvidsten, Trym Vegard and Roithner, Matthias and Benth, Fred Espen and Zeyringer, Marianne},
  year         = {2025},
  title        = {Driving towards net-zero: the impact of electric vehicle flexibility participation on a future Norwegian electricity system},
  journal      = {Environmental Research: Infrastructure and Sustainability},
  volume       = {5},
  number       = {2},
  pages        = {025019},
  doi          = {10.1088/2634-4505/ade0e6}
}

@article{Hofmann_2025,
  author       = {Hofmann, Fabian and Tries, Cornelius and Neumann, Fabian and Zeyen, Elisabeth and Brown, Tom},
  year         = {2025},
  title        = {{H2} and {CO2} network strategies for the European energy system},
  journal      = {Nature Energy},
  volume       = {10},
  number       = {6},
  pages        = {715--724},
  doi          = {10.1038/s41560-025-01752-6}
}

@article{Rahdan_2024,
  author       = {Rahdan, Parisa and Zeyen, Elisabeth and Gallego-Castillo, Cristobal and Victoria, Marta},
  year         = {2024},
  title        = {Distributed photovoltaics provides key benefits for a highly renewable European energy system},
  journal      = {Applied Energy},
  volume       = {360},
  pages        = {122721},
  doi          = {10.1016/j.apenergy.2024.122721}
}

@article{ReveronBaecker_Candas_2022,
  author       = {Reveron Baecker, Beneharo and Candas, Soner},
  year         = {2022},
  title        = {Co-optimizing transmission and active distribution grids to assess demand-side flexibilities of a carbon-neutral German energy system},
  journal      = {Renewable and Sustainable Energy Reviews},
  volume       = {163},
  pages        = {112422},
  doi          = {10.1016/j.rser.2022.112422}
}

@article{Cao_2021,
  author       = {Cao, Karl-Ki\^{e}n and Pregger, Thomas and Haas, Jannik and Lens, Hendrik},
  year         = {2021},
  title        = {To prevent or promote grid expansion? Analyzing the future role of power transmission in the European energy system},
  journal      = {Frontiers in Energy Research},
  volume       = {8},
  pages        = {541495},
  doi          = {10.3389/fenrg.2020.541495},
   url          = {https://www.frontiersin.org/journals/energy-research/articles/10.3389/fenrg.2020.541495/full}
}

@article{Ritter_2019,
  author       = {Ritter, David and Meyer, Robert and Koch, Matthias and Haller, Markus and Bauknecht, Dierk and Heinemann, Christoph},
  year         = {2019},
  title        = {Effects of a delayed expansion of interconnector capacities in a high {RES-E} European electricity system},
  journal      = {Energies},
  volume       = {12},
  number       = {16},
  pages        = {3098},
  doi          = {10.3390/en12163098}
}

@article{Neumann_Brown_2023,
  author       = {Neumann, Fabian and Brown, Tom},
  year         = {2023},
  title        = {Broad ranges of investment configurations for renewable power systems, robust to cost uncertainty and near-optimality},
  journal      = {iScience},
  volume       = {26},
  number       = {5},
  pages        = {106702},
  doi          = {10.1016/j.isci.2023.106702}
}

@misc{Franken_Riepin_Brown_2026,
  author        = {Franken, Lukas and Riepin, Iegor and Brown, Tom},
  year          = {2026},
  title         = {Accelerating fossil gas independence in Europe},
  eprint        = {2607.21048},
  archivePrefix = {arXiv},
  primaryClass  = {econ.GN},
  url           = {https://arxiv.org/abs/2607.21048},
  note          = {Preprint, Technische Universit\"{a}t Berlin.}
}

@report{ENTSOE_ENTSOG_2025_TYNDP,
  author       = {{ENTSO-E} and {ENTSOG}},
  year         = {2025},
  title        = {{TYNDP} 2024 Scenarios Report --- Final Version},
  institution  = {European Network of Transmission System Operators for Electricity and European Network of Transmission System Operators for Gas},
  address      = {Brussels},
  month        = {January},
  url          = {https://2024.entsos-tyndp-scenarios.eu/}
}

@article{victoria2019role,
  title={The role of storage technologies throughout the decarbonisation of the sector-coupled European energy system},
  author={Victoria, Marta and Zhu, Kun and Brown, Tom and Andresen, Gorm B and Greiner, Martin},
  journal={Energy Conversion and Management},
  volume={201},
  pages={111977},
  year={2019},
  publisher={Elsevier},
  doi={10.1016/j.enconman.2019.111977}
}

@article{bogdanov2024role,
  title={Role of smart charging of electric vehicles and vehicle-to-grid in integrated renewables-based energy systems on country level},
  author={Bogdanov, Dmitrii and Breyer, Christian},
  journal={Energy},
  volume={301},
  pages={131635},
  year={2024},
  publisher={Elsevier}
}

@article{Horsch_2018,
   title={PyPSA-Eur: An open optimisation model of the European transmission system},
   volume={22},
   ISSN={2211-467X},
   url={http://dx.doi.org/10.1016/j.esr.2018.08.012},
   DOI={10.1016/j.esr.2018.08.012},
   journal={Energy Strategy Reviews},
   publisher={Elsevier BV},
   author={Hörsch, Jonas and Hofmann, Fabian and Schlachtberger, David and Brown, Tom},
   year={2018},
   month=Nov, pages={207–215} }

@article{PyPSA,
   author = {T. Brown and J. H\"orsch and D. Schlachtberger},
   title = {{PyPSA: Python for Power System Analysis}},
   journal = {Journal of Open Research Software},
   volume = {6},
   issue = {1},
   number = {4},
   year = {2018},
   eprint = {1707.09913},
   url = {https://doi.org/10.5334/jors.188},
   doi = {10.5334/jors.188}
}

@misc{gurobi,
  author = {{Gurobi Optimization, LLC}},
  title = {{Gurobi Optimizer Reference Manual}},
  year = 2026,
  url = "https://www.gurobi.com"
}

@article{linopy, doi = {10.21105/joss.04823}, url = {https://doi.org/10.21105/joss.04823}, year = {2023}, publisher = {The Open Journal}, volume = {8}, number = {84}, pages = {4823}, author = {Hofmann, Fabian}, title = {Linopy: Linear optimization with n-dimensional labeled variables}, journal = {Journal of Open Source Software} }

@techreport{metcalfe2026ai,
  title       = {{AI} in charge: Large-scale experimental evidence on electric vehicle charging demand},
  author      = {Metcalfe, Robert D. and Schein, Andrew and Simpson, Cohen R. and Sun, Yixin},
  year        = {2026},
  institution = {National Bureau of Economic Research},
  type        = {Working Paper},
  number      = {34709},
  doi         = {10.3386/w34709}
}

@article{kittel2026long,
  title={Long-duration electricity storage needs for coping with Dunkelflaute events in Europe},
  author={Kittel, Martin and Roth, Alexander and Schill, Wolf-Peter},
  journal={Nature Communications},
  volume={17},
  number={1},
  pages={4210},
  year={2026},
  publisher={Nature Publishing Group UK London}
}

@article{Frank2025,
author = {Frank, Fabio and Gnann, Till and Speth, Daniel and Weissenburger, Bastian and Lux, Benjamin},
year = {2025},
month = {06},
pages = {100227},
title = {Potential impact of controlled electric car charging and vehicle-to-grid on Germany’s future power system},
volume = {19},
journal = {Advances in Applied Energy},
doi = {10.1016/j.adapen.2025.100227}
}

@unpublished{bucksteeg2026plugged,
  title  = {Is it plugged in? Impact of Vehicle-to-grid and the Connecting Behavior on the European Power System},
  author = {Bucksteeg, Michael and Chen, Hengsi and Delic, Mensur and Poier, Stefan},
  year   = {2026},
  note   = {Preprint, Research Square},
  doi    = {10.21203/rs.3.rs-8784558/v1}
}

@article{owens2022can,
  title={Can vehicle-to-grid facilitate the transition to low carbon energy systems?},
  author={Owens, James and Miller, Ian and Gen{\c{c}}er, Emre},
  journal={Energy Advances},
  volume={1},
  number={12},
  pages={984--998},
  year={2022},
  publisher={The Royal Society of Chemistry}
}

@misc{entsoe2025eraaData,
  author       = {{ENTSO-E}},
  title        = {{ERAA 2025 modelling data}},
  year         = {2025},
  url          = {https://eepublicdownloads.blob.core.windows.net/public-cdn-container/clean-documents/sdc-documents/ERAA/ERAA_2025_DemandData.zip},
  note         = {Accessed 22 October 2026}
}

@techreport{entsoe2025eraaNote,
  author      = {{ENTSO-E}},
  title       = {{ERAA 2025 Call-for-Evidence dataset: Explanatory Note}},
  institution = {European Network of Transmission System Operators for Electricity},
  address     = {Brussels},
  year        = {2025},
  month       = dec,
  url         = {https://eepublicdownloads.blob.core.windows.net/public-cdn-container/clean-documents/sdc-documents/ERAA/ERAA_2025_ExplanatoryNoteOnDataRelease.pdf}
}

@techreport{acer2025fnaMethodology,
  author       = {ACER},
  title        = {{Flexibility needs assessment methodology 2025}},
  institution  = {{ACER}},
  year         = {2025},
  url          = {https://www.acer.europa.eu/sites/default/files/documents/Individual\%20Decisions_annex/ACER-Decision-05-2025-FNAM-Annex-I.pdf},
  note         = {Annex I to ACER Decision 05/2025, 25 July 2025}
}

@techreport{jrc2023ccus,
  author      = {{EU-JRC}},
  title       = {Carbon Capture, Utilisation and Storage in the European Union},
  institution = {European Commission},
  year        = {2023},
  url         = {https://setis.ec.europa.eu/carbon-capture-utilisation-and-storage-european-union-0_en}
}

@misc{Eurostat_households,
  author       = {{Eurostat}},
  title        = {Number of households by household composition, number of children and age of youngest child (lfst\_hhnhtych)},
  year         = {2025},
  howpublished = {Eurostat database},
  url          = {https://ec.europa.eu/eurostat/databrowser/view/lfst_hhnhtych/default/table},
  note         = {Accessed 6 November 2026}
}

@article{hasselwander2025will,
  title={How will future BEV models develop? Market potential of different battery technologies assessed by a ML-based manufacturer agent},
  author={Hasselwander, Samuel and Rettich, Julian and Schmid, Stephan and Siefkes, Tjark},
  journal={Journal of Energy Storage},
  volume={131},
  pages={117195},
  year={2025},
  publisher={Elsevier}
}

@article{DavisHausmanRose2023,
  author  = {Davis, Lucas W. and Hausman, Catherine and Rose, Nancy L.},
  title   = {Transmission Impossible? Prospects for Decarbonizing the US Grid},
  journal = {Journal of Economic Perspectives},
  year    = {2023},
  volume  = {37},
  number  = {4},
  pages   = {155--180},
  doi     = {10.1257/jep.37.4.155}
}

@techreport{ENTSOE_2024_FlexibilityNeeds,
  author      = {{ENTSO-E}},
  year        = {2024},
  title       = {System Flexibility Needs for the Energy Transition},
  institution = {European Network of Transmission System Operators for Electricity},
  month       = {December},
  type        = {ENTSO-E Report},
  url         = {https://eepublicdownloads.blob.core.windows.net/public-cdn-container/clean-documents/Publications/System_Needs/entso-e_System_Needs_Energy_Transition_v10.pdf}
}

\clearpage

\section*{Acknowledgments}
We thank Lukas Franken for valuable comments on the manuscript. We acknowledge the PyPSA-Eur developer community, and the Copernicus Climate Change Service for ERA5 weather reanalysis data. This work was funded by Centre for Net Zero.
 
\section*{Author contributions}
A.H., K.S. and G.C. conceived the study and led its design. K.S. led the modelling, building and development of the PyPSA-Eur-Flex model and scenario framework.  I.G. further developed the model, carried out the sensitivity analyses and produced the final results. G.C. supervised the modelling work. A.H. led the drafting of the manuscript, with support from I.G. and A.W. All authors contributed to the interpretation of the results, reviewed the manuscript and approved the final version.

\section*{Competing interests}
A.H., I.G., G.C. and A.W. are paid employees of Octopus Energy Group (OEG), working at Centre for Net Zero (CNZ), an autonomous research unit within OEG. CNZ is funded by OEG, as well as through grants from government and philanthropy. Octopus Energy offers smart charging and vehicle-to-grid electricity tariffs; it had no role in the study design, analysis or interpretation, or in the decision to publish. K.S. was employed by CNZ while this work was carried out and is now employed by Eclipse Power Group. This research represents the authors' own analysis and views and was not conducted in an official capacity on behalf of any affiliated entity. The authors declare no other competing interests. 

\clearpage

\section*{Appendix}

\begin{figure}[H]
    \centering
    \includegraphics[width=\textwidth]{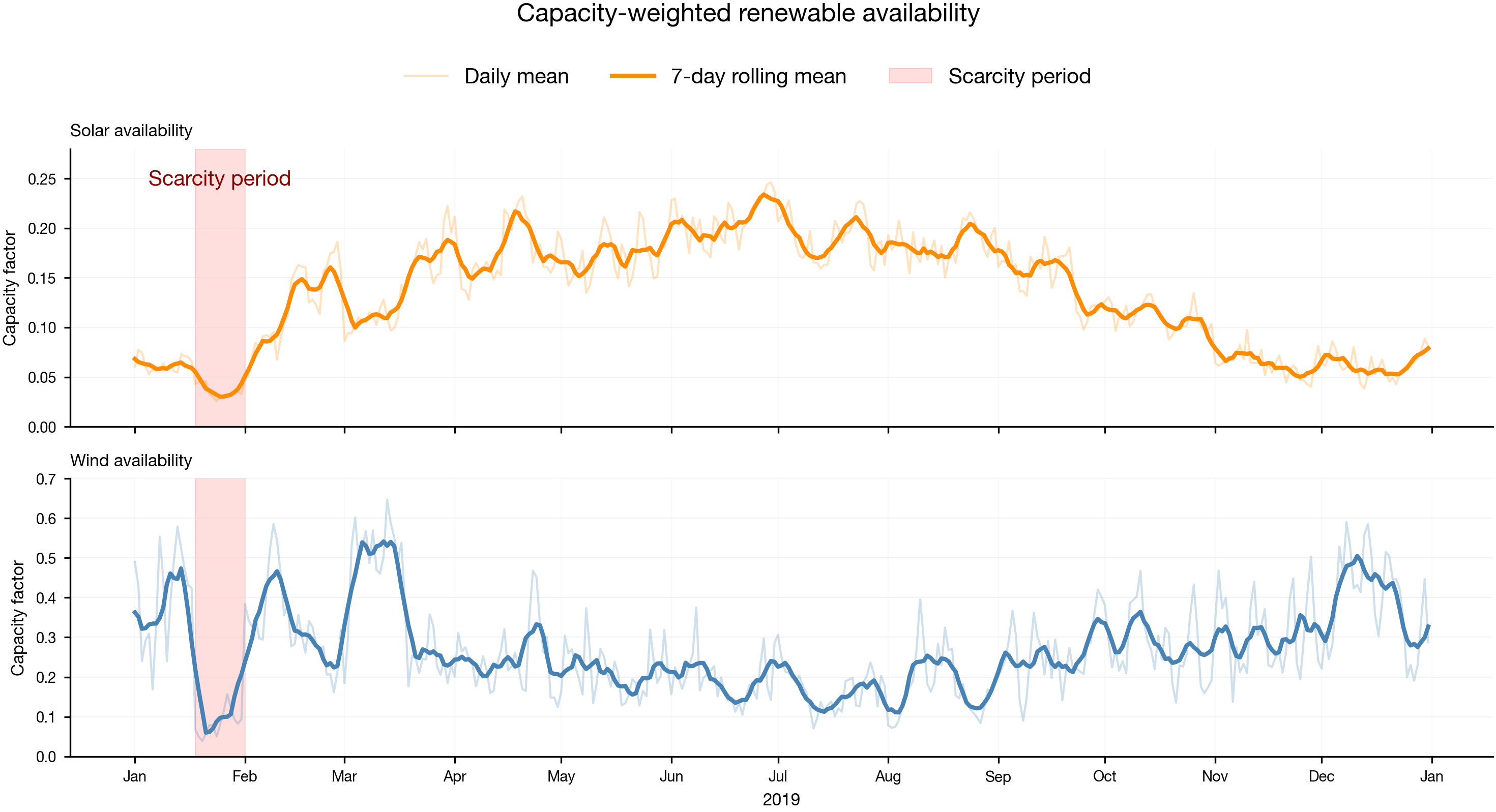}
    \par\medskip
    \begin{minipage}{\textwidth}
    \textbf{Appendix Fig.~1 $|$ Renewable availability and the imposed scarcity window.} Daily (thin line) and seven-day rolling (thick line) capacity factors for solar (top) and wind (bottom) in the 2019 reference year, with the imposed two-week scarcity window highlighted in red.
    \end{minipage}
\end{figure}

\begin{figure}[H]
    \centering
    \includegraphics[width=\textwidth]{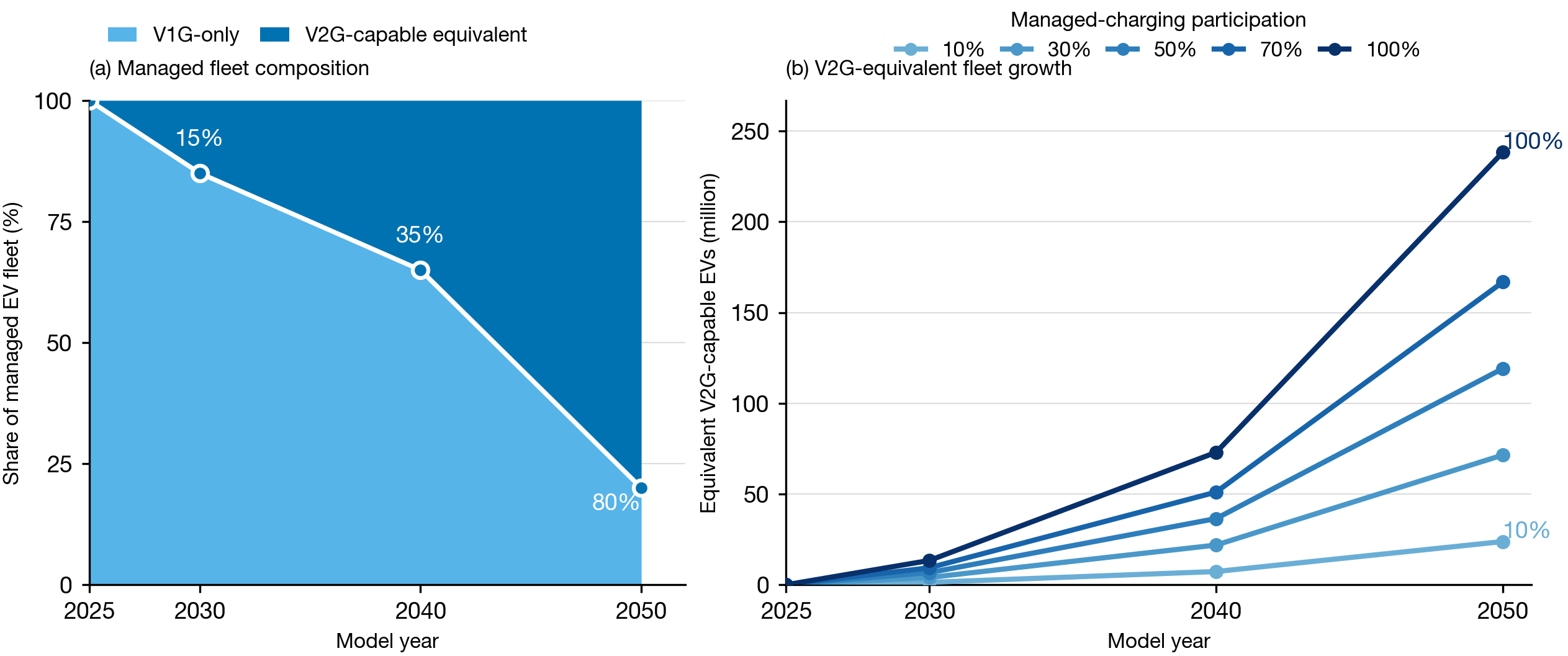}
    \par\medskip
    \begin{minipage}{\textwidth}
    \textbf{Appendix Fig.~2 $|$ Composition and growth of the flexible EV fleet.} \textbf{a}, Share of the managed-charging fleet comprising V1G-only and V2G-capable equivalent vehicles, based on year-specific V2G availability assumptions. \textbf{b}, Growth in the equivalent V2G-capable fleet across managed-charging participation levels, reflecting both EV fleet growth and increasing V2G availability. Equivalent vehicle counts are derived from aggregate nominal V2G power capacity and the assumed per-vehicle charging rate; lines between model years are interpolated for visualisation only.
    \end{minipage}
\end{figure}

\begin{figure}[H]
    \centering
    \includegraphics[width=\textwidth]{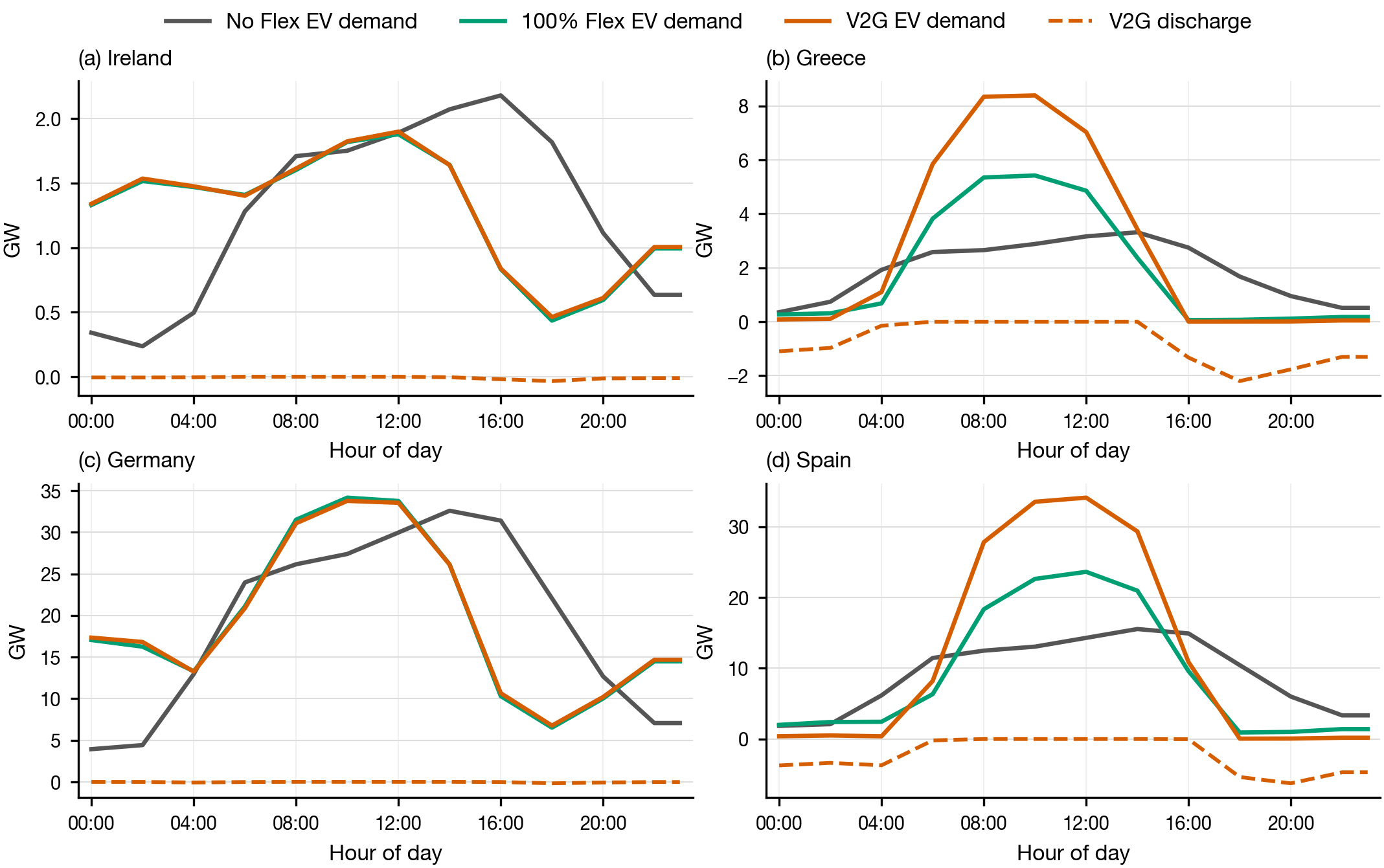}
    \begin{minipage}{\textwidth}
    \textbf{Appendix Fig.~3 $|$ Optimal charging profiles differ between systems.} Average diurnal EV charging and V2G discharge profiles in 2050 under inflexible charging, 100\% smart charging and V2G for \textbf{a}, Ireland; \textbf{b}, Greece; \textbf{c}, Germany; \textbf{d}, Spain.
    \end{minipage}
\end{figure}

\begin{figure}[H]
    \centering
    \includegraphics[width=\textwidth]{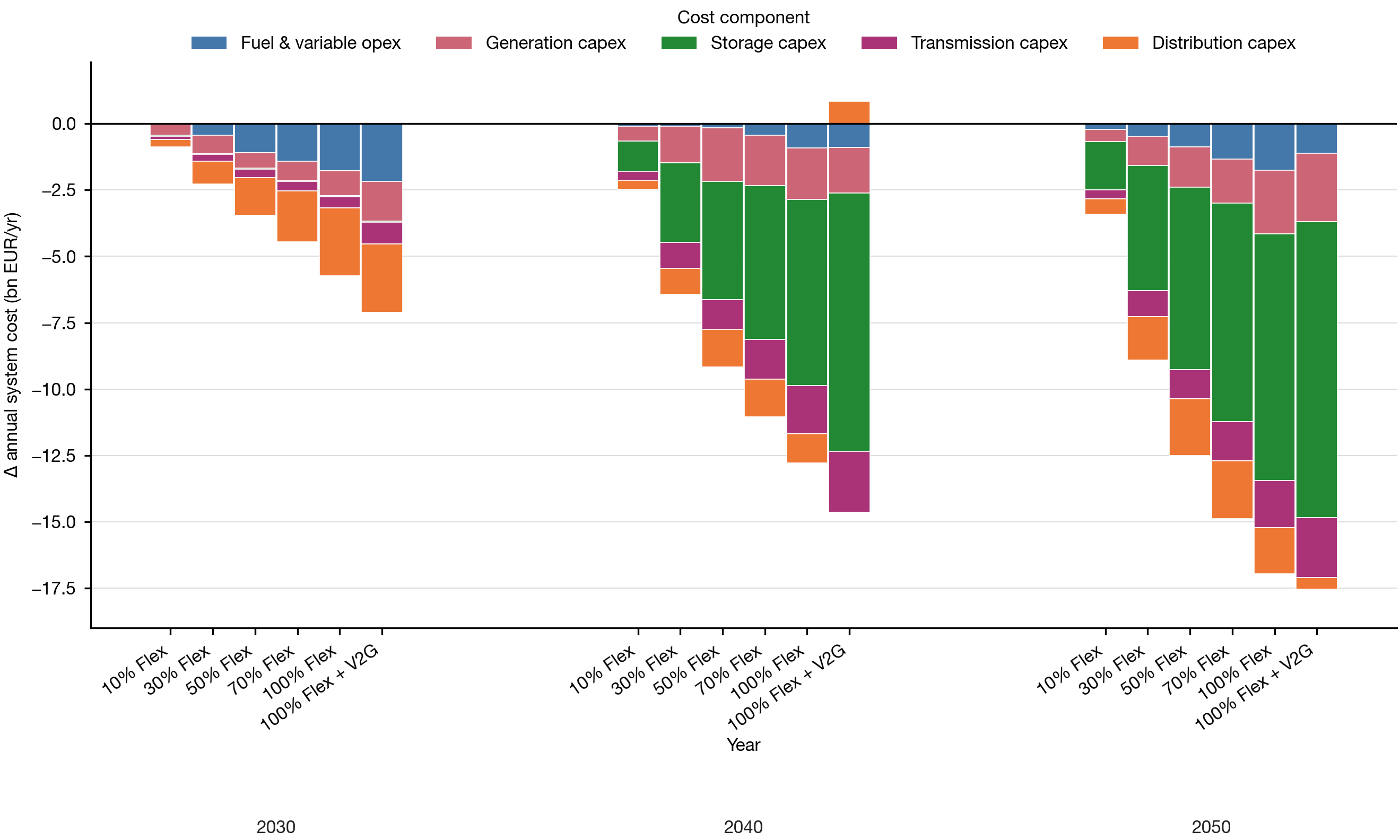}
    \par\medskip
    \begin{minipage}{\textwidth}
    \textbf{Appendix Fig.~4 $|$ Sources of system-cost savings.} Change in annual system cost relative to inflexible charging in the central pathway, by participation level and year, decomposed into fuel and variable operating costs and annualised capital costs for generation, storage, transmission and distribution. Negative values indicate savings.
    \end{minipage}
\end{figure}

\begin{figure}[H]
    \centering
    \includegraphics[width=\textwidth]{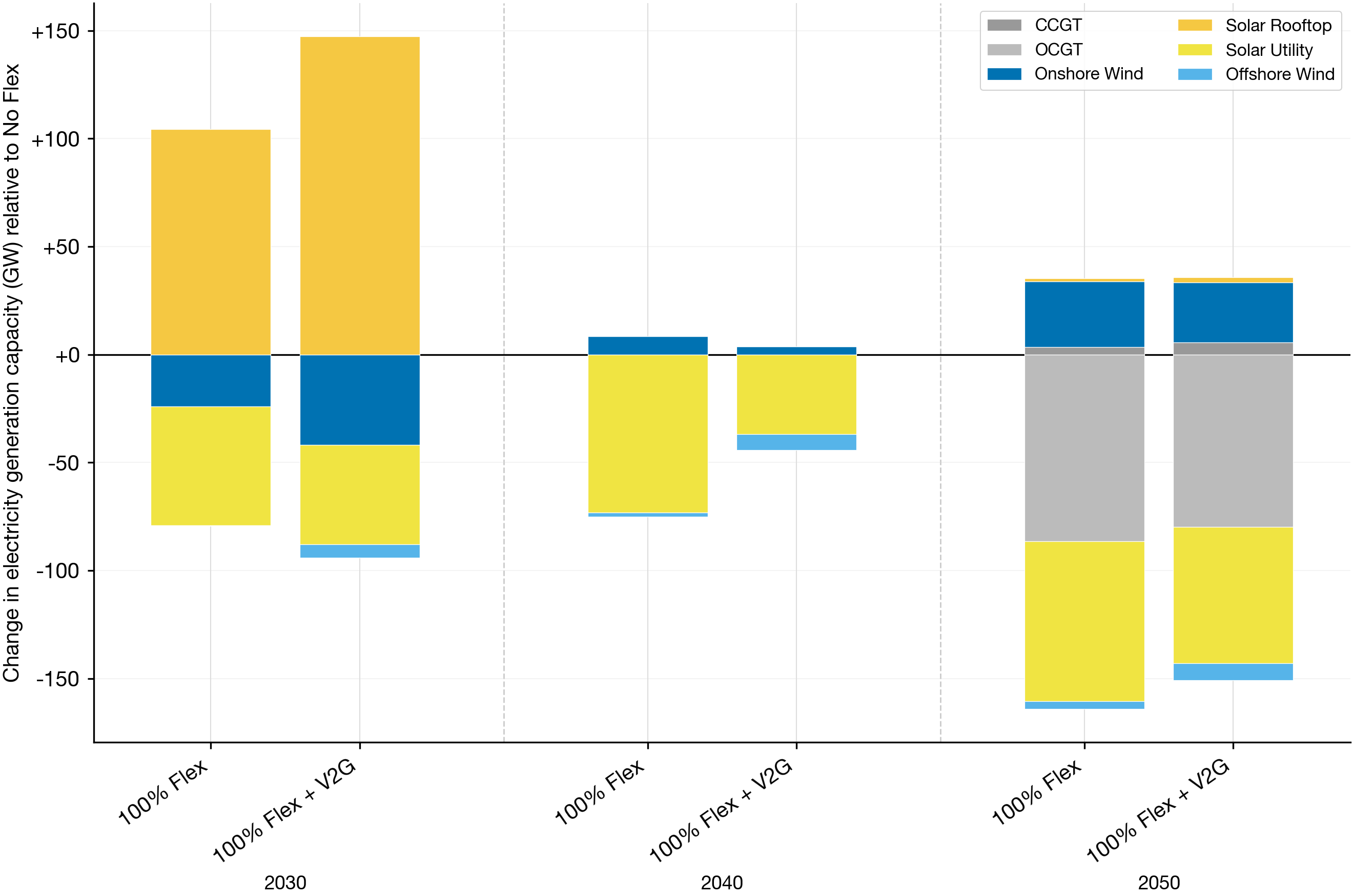}
    \par\medskip
    \begin{minipage}{\textwidth}
    \textbf{Appendix Fig.~5 $|$ Flexibility brings rooftop solar forward.} Change in installed generation capacity by technology relative to inflexible charging in the central pathway, by flexibility level and year. Positive values indicate additional capacity and negative values avoided capacity.
    \end{minipage}
\end{figure}

\begin{figure}[H]
    \centering
    \includegraphics[width=\textwidth]{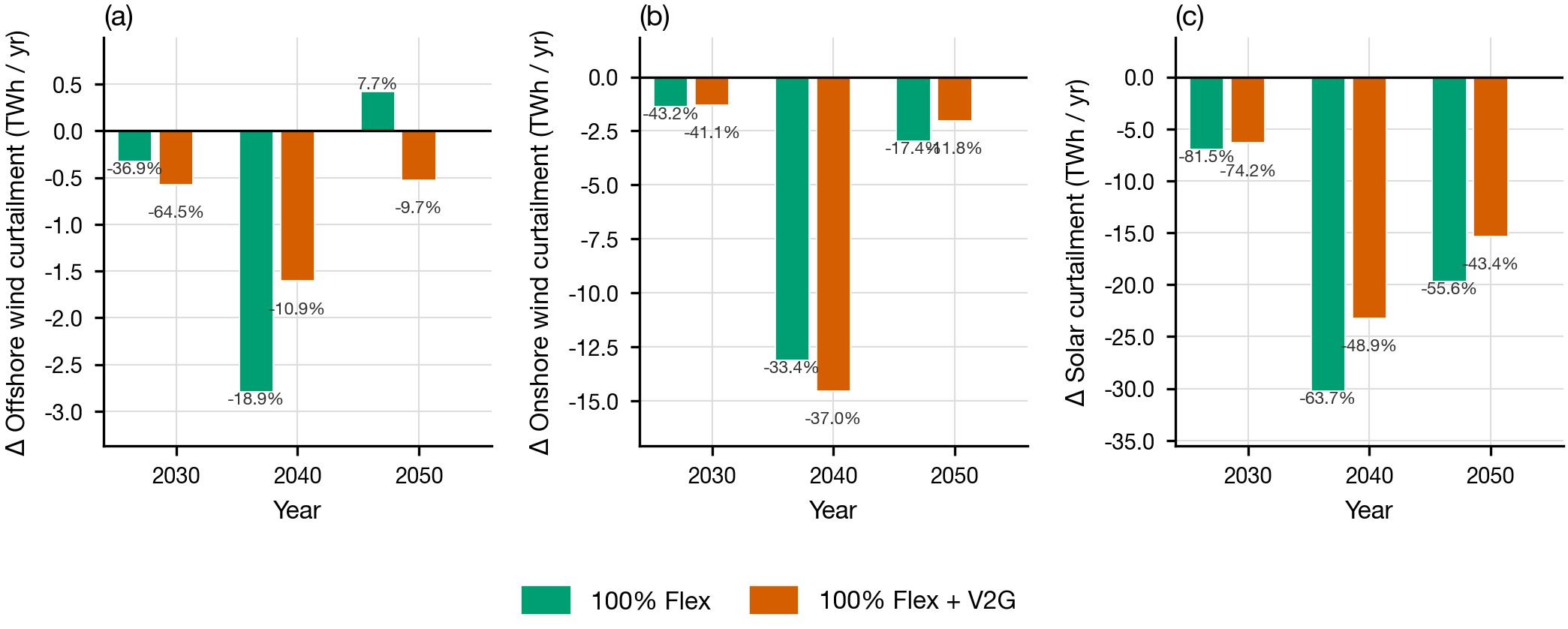}
    \begin{minipage}{\textwidth}
    \textbf{Appendix Fig.~6 $|$ Curtailment falls for every renewable technology.} Change in curtailment of \textbf{a}, offshore wind; \textbf{b}, onshore wind; \textbf{c}, solar, relative to inflexible charging, by flexibility level and year (central pathway).
    \end{minipage}
\end{figure}

\begin{figure}[H]
    \centering
    \includegraphics[width=\textwidth]{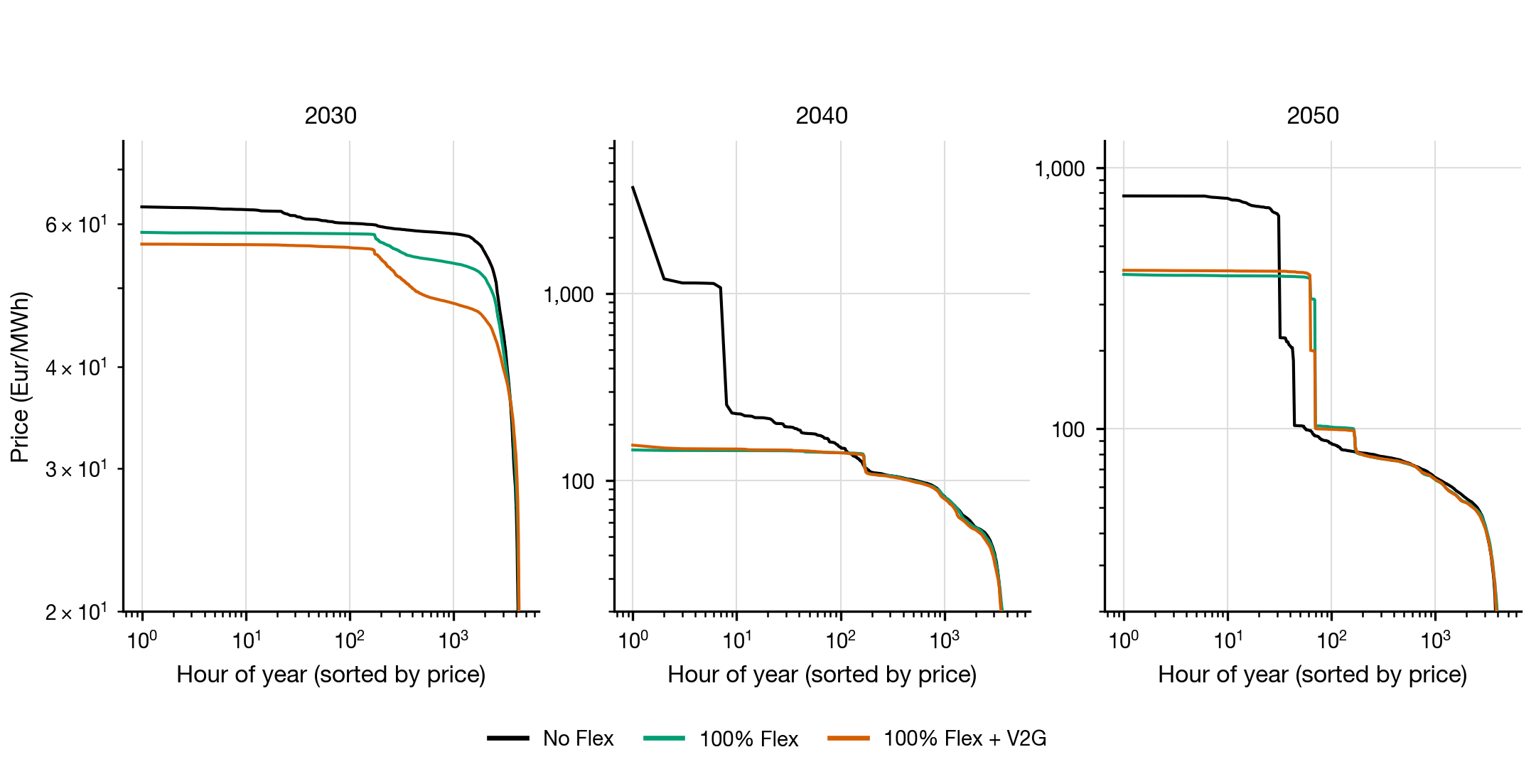}
    \begin{minipage}{\textwidth}
    \textbf{Appendix Fig.~7 $|$ Flexibility truncates the upper tail of prices.} Load-weighted nodal marginal price duration curves (main panels) and upper-tail detail (insets) for 2030, 2040 and 2050 under inflexible charging, 100\% smart charging and V2G (central pathway). Values are model-implied shadow prices.
    \end{minipage}
\end{figure}

\begin{figure}[H]
    \centering
    \includegraphics[width=\textwidth]{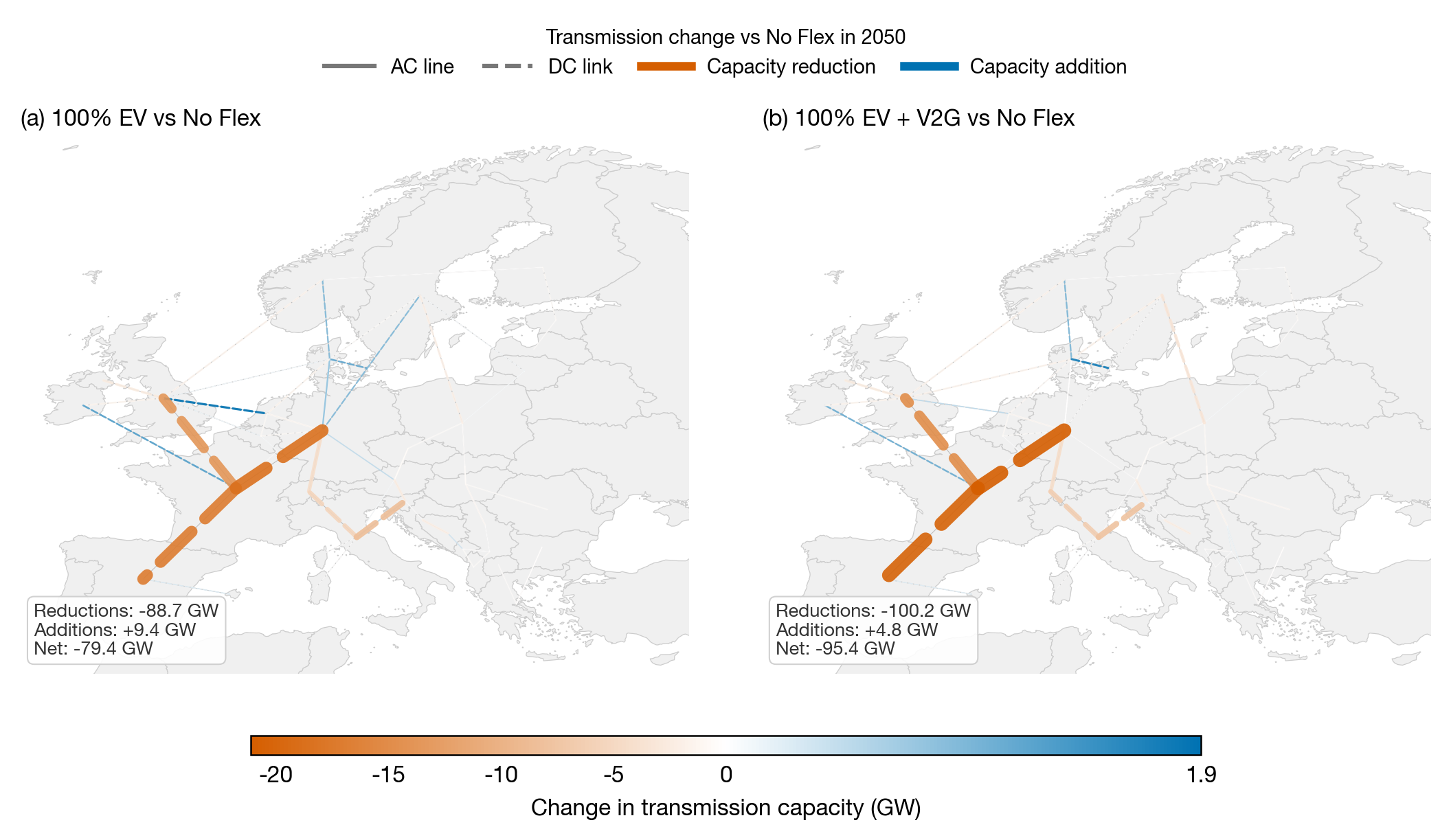}
    \par\medskip
    \begin{minipage}{\textwidth}
    \textbf{Appendix Fig.~8 $|$ Flexibility reallocates cross-border transmission.} Change in cross-border transmission capacity in 2050 under 100\% smart charging with V2G relative to inflexible charging (central pathway). Orange lines indicate capacity reductions and blue lines additions; line style distinguishes AC lines and DC links.
    \end{minipage}
\end{figure}

\begin{figure}[H]
    \centering
    \includegraphics[width=\textwidth]{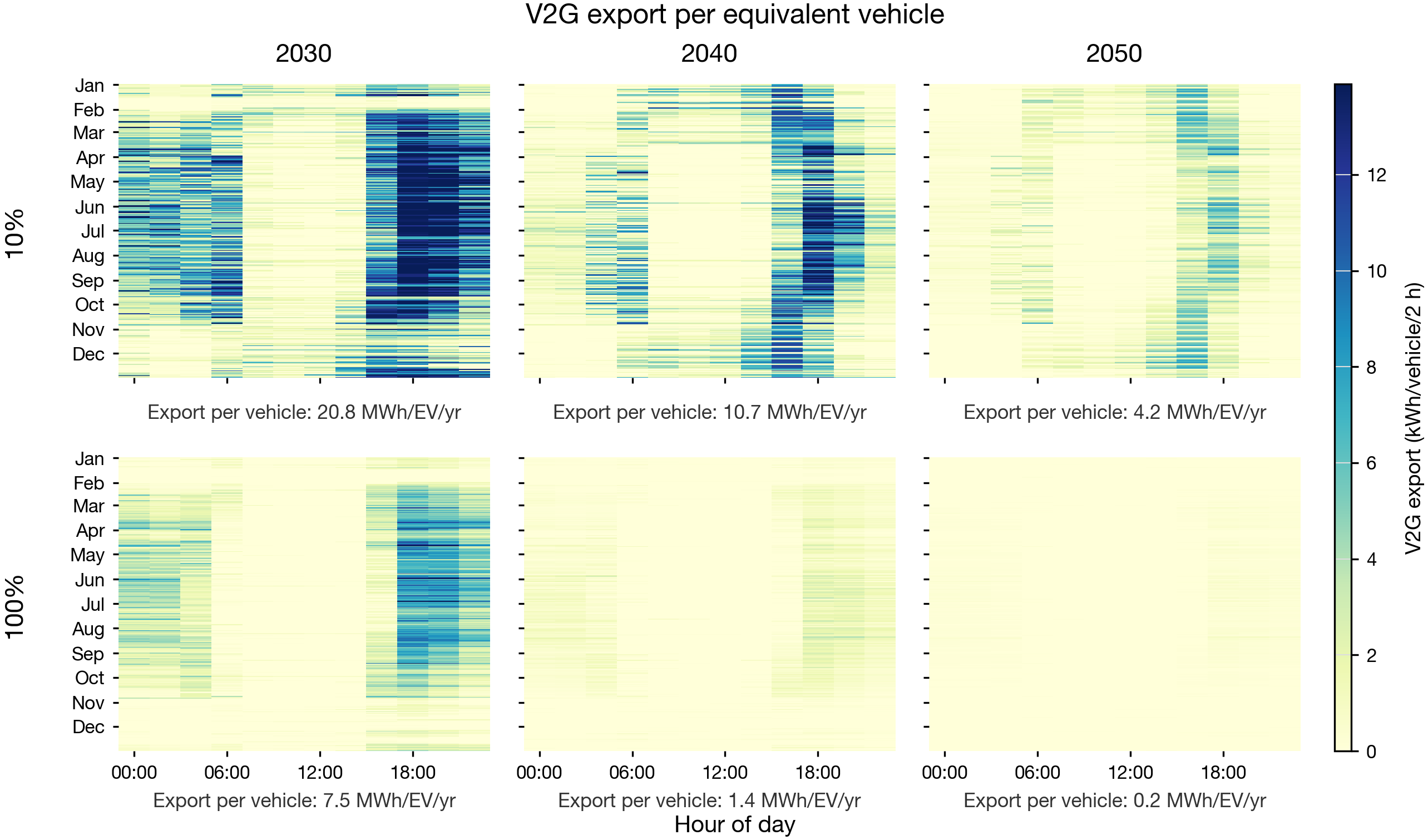}
    \par\medskip
    \begin{minipage}{\textwidth}
    \textbf{Appendix Fig.~9 $|$ V2G dispatch declines with participation.} Grid-side V2G export per equivalent vehicle by day of year and hour of day, for each model year and participation level (central pathway).
    \end{minipage}
\end{figure}

\begin{figure}[H]
    \centering
    \includegraphics[width=\textwidth]{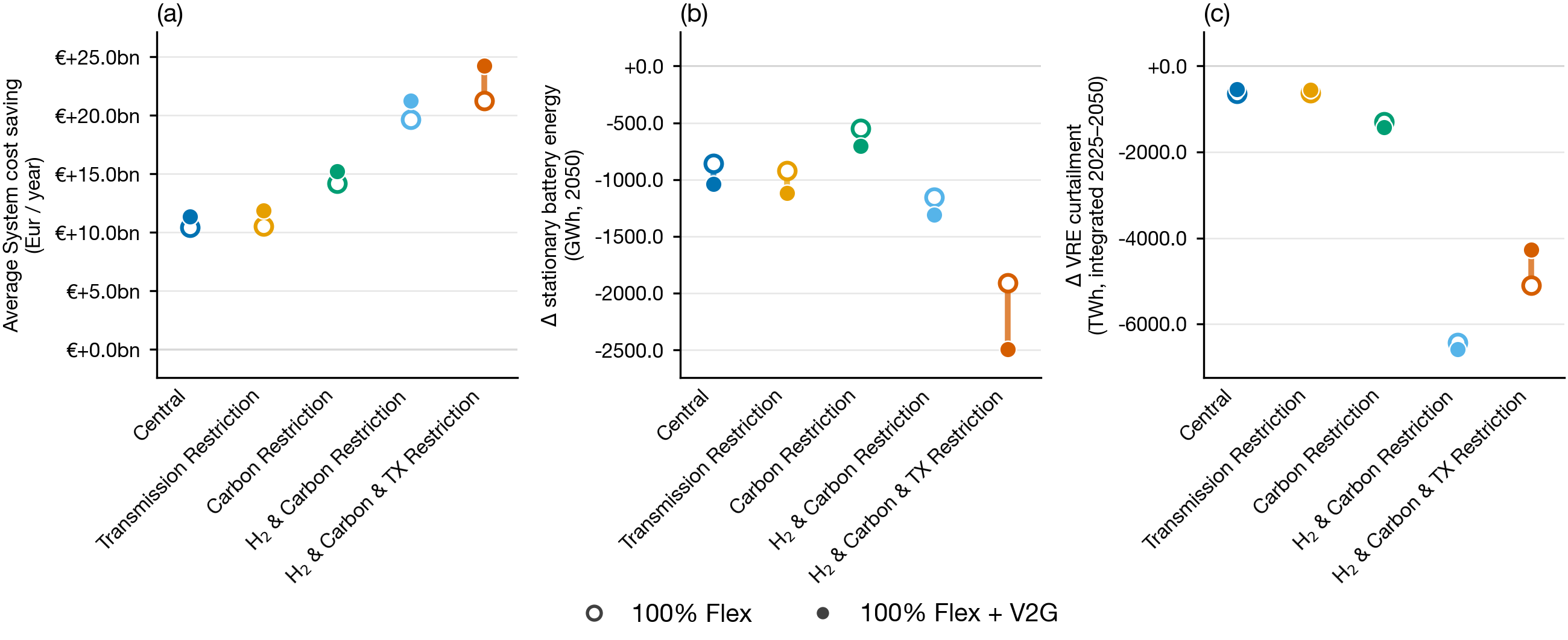}
    \begin{minipage}{\textwidth}
    \textbf{Appendix Fig.~10 $|$ System effects of flexibility across supply-side futures.} Change relative to inflexible charging under 100\% smart charging and 100\% smart charging with V2G, for each supply-side future in 2040 and 2050: \textbf{a}, annual system cost (€ billion); \textbf{b}, stationary battery energy capacity; \textbf{c}, renewable curtailment.
    \end{minipage}
\end{figure}

\end{document}